\documentclass[%
 reprint,
 superscriptaddress,
 amsmath,amssymb,
 aps,
prl,
]{revtex4-2}

\usepackage{graphicx}
\usepackage{dcolumn}
\usepackage{bm}

\usepackage{amsmath}
\usepackage{amssymb}
\usepackage{booktabs}
\usepackage{hyperref}
\hypersetup{
    colorlinks,
    citecolor=blue,
    linkcolor=blue,
    urlcolor=blue
}

\usepackage[whole]{bxcjkjatype}
\usepackage[normalem]{ulem}
\usepackage{color}
\usepackage{soul}
\definecolor{americanrose}{rgb}{1.0, 0.01, 0.24}
\definecolor{electricpurple}{rgb}{0.75, 0.0, 1.0}
\definecolor{vividgreen}{rgb}{0.0, 0.6, 0.0}

\newcommand{\Eref}[1]{Eq.~\eqref{#1}}
\newcommand{\EEref}[1]{Equation~\eqref{#1}}
\newcommand{\Fref}[1]{Fig.~\ref{#1}}
\newcommand{\FFref}[1]{Figure~\ref{#1}}

\begin{document}

\preprint{APS/123-QED}

\title{Design Principles of Efficient and Precise Quantum Clocks}

\author{Hayato Yunoki}
 \email{yunoki@biom.t.u-tokyo.ac.jp}
\affiliation{Department of Information and Communication Engineering, Graduate School of Information Science and Technology, The University of Tokyo, Tokyo 113-8656, Japan}

\author{Yoshihiko Hasegawa}%
 \email{hasegawa@biom.t.u-tokyo.ac.jp}
\affiliation{Department of Electrical Engineering and Information Systems, Graduate School of Engineering, The University of Tokyo, Tokyo 113-8656, Japan}

\begin{abstract}
Clocks are indispensable to everyday life, and cutting-edge industry and science have continually demanded greater timekeeping precision. Consequently, in recent years, the quantum clocks, which are minimal clock models constrained only by the principles of quantum mechanics, have attracted significant attention. These models allow us to study the limits of the precision that can be achieved in principle and the energy efficiency required to achieve it. Through thermodynamic and kinetic bounds, it has become clear that quantum clocks can achieve higher precision and efficiency than the fundamental limits of classical systems. However, which models and designs realize this quantum advantage has remained unclear. Here, we address this question using quantum kinetic uncertainty relations for continuous measurement. Although many such relations have been derived, we show that their bounds generally cannot be saturated and therefore do not provide design principles. We derive a tight, saturable kinetic uncertainty relation for continuous measurement. Using this, we provide design principles for quantum clocks that surpass classical limit on precision and efficiency, as well as designs that are absolutely unable to surpass the classical limit. 
\end{abstract}

\maketitle

\paragraph{Introduction.---}
High-precision clocks have enriched our lives and driven the advancement of science, with applications ranging from GPS positioning to gravity detection \cite{bothwellResolvingGravitationalRedshift2022}. Modern atomic clocks are used as extremely precise timepieces, but is it possible to build a clock with even greater precision? Quantum clocks are minimal clock models governed solely by the principles of quantum mechanics, and provide a framework for studying the limits of precision achievable in principle \cite{erkerAutonomousQuantumClocks2017, woodsQuantumClocksAre2022}. Furthermore, from the perspective of energy efficiency, it is believed that modern atomic clocks consume far more energy than the minimum required to achieve their precision \cite{erkerAutonomousQuantumClocks2017}. Quantum clocks also allow us to explore the limits of this efficiency \cite{schwarzhansAutonomousTemporalProbability2021, milburnThermodynamicsClocks2020b, pearsonMeasuringThermodynamicCost2021}. Interest in quantum clocks has grown in recent years, and experimental implementations have also been carried out \cite{pearsonMeasuringThermodynamicCost2021, heEffectMeasurementBackaction2023, wadhiaEntropicCostsExtracting2025}.

\begin{figure}[t]
\includegraphics[width=\linewidth]{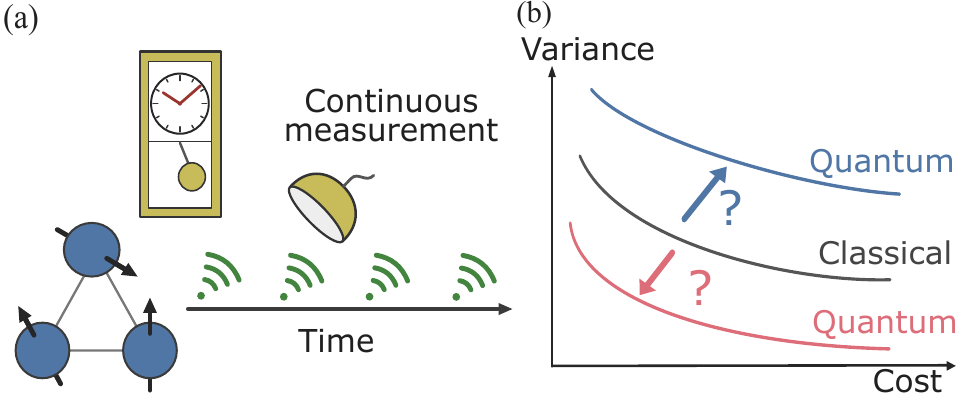}
\caption{\label{fig_quantum_clock_introduction}
(a) Signals emitted by an open quantum system are continuously monitored, and ticks are defined from the measurement record. (b) Schematic illustration of this work. Clocks exhibit a trade-off between precision and cost. Using the newly derived KUR, we identify design principles that enable precision beyond the classical limit (gray), shown in red, and those that lead to worse precision than the classical limit, shown in blue.}
\end{figure}

In the early stages of quantum clock research, within the context of metrology, a stopwatch-type approach was considered, in which elapsed time is measured by estimating the phase through measurements of an evolving quantum state. In recent years, chime-type quantum clocks have been studied, in which signals emitted by an open quantum system are continuously monitored and ticks are defined from the measurement record (see \Fref{fig_quantum_clock_introduction}(a)) \cite{erkerAutonomousQuantumClocks2017, milburnThermodynamicsClocks2020b, woodsAutonomousTickingClocks2021, schwarzhansAutonomousTemporalProbability2021, woodsQuantumClocksAre2022, dostQuantumAdvantagesTimekeeping2023, silvaTickingClocksQuantum2023, meierPrecisionNotLimited2025, prechOptimalTimeEstimation2025, pearsonMeasuringThermodynamicCost2021, heEffectMeasurementBackaction2023, wadhiaEntropicCostsExtracting2025}. A typical example is photon counting, where one tick is registered when a certain number of photons has been detected. The chime-type clock continuously conveys timing information to an observer and, since the measurement does not disturb the quantum state, provide a more complete scheme. We therefore consider quantum clocks that operate as chimes.

As research on quantum clocks has progressed, two important aspects have attracted particular attention. The first is the existence of a quantum advantage in clock precision \cite{budroniTickingclockPerformanceEnhanced2021a, woodsQuantumClocksAre2022, dostQuantumAdvantagesTimekeeping2023}. The second is that clocks necessarily incur a thermodynamic cost in the form of entropy production \cite{baratoCostPrecisionBrownian2016, erkerAutonomousQuantumClocks2017, milburnThermodynamicsClocks2020b, pearsonMeasuringThermodynamicCost2021} or a kinetic cost in the form of dynamical activity \cite{meierFundamentalAccuracyResolutionTradeOff2023, heEffectMeasurementBackaction2023, prechOptimalTimeEstimation2025}, which quantifies the activity of the system. When discussing these perspectives, thermodynamic uncertainty relation (TUR) \cite{baratoThermodynamicUncertaintyRelation2015, gingrichDissipationBoundsAll2016, horowitzThermodynamicUncertaintyRelations2020} and kinetic uncertainty relation (KUR) \cite{garrahanSimpleBoundsFluctuations2017, diterlizziKineticUncertaintyRelation2019} serve as a central framework. These were originally discovered in the field of classical stochastic thermodynamics. In their standard forms, the following inequalities hold for classical Markov jump processes:
\begin{equation}
    \frac{\mathcal{N}^2}{\mathcal{S}^2} \geq \frac{1}{\mathcal{C}},
    \label{eq_classical_uncertainty}
\end{equation}
Here, $\mathcal{S}$ and $\mathcal{N}^2$ represent the mean and variance of the observable, respectively (see \Eref{eq_setup_noise_signal} for the exact definitions). The left hand side is the squared ratio of noise to signal and characterizes the precision. For the TUR, the observable is a current and  $\mathcal{C} = \Sigma/2$, where $\Sigma$ is the entropy production. This relation states that improving the precision of the current requires a thermodynamic cost. For the KUR, the observable is a general counting observable and $\mathcal{C} = \mathcal{A}_c$, where $\mathcal{A}_c$ represents the average number of jumps, or dynamical activity. This relation states that achieving high precision requires a kinetic cost.

These relations have been extended to quantum systems. In particular, have been derived primarily under continuous measurement as a natural quantum extension of classical Markov jump processes \cite{hasegawaQuantumThermodynamicUncertainty2020, vanvuThermodynamicsPrecisionMarkovian2022, hasegawaThermodynamicUncertaintyRelation2022, hasegawaUnifyingSpeedLimit2023, nakajimaSymmetriclogarithmicderivativeFisherInformation2023, heEffectMeasurementBackaction2023,hasegawaThermodynamicConcentrationInequalities2024, nishiyamaExactSolutionQuantum2024, prechRoleQuantumCoherence2025, vanvuFundamentalBoundsPrecision2025, yunokiQuantumSpeedLimit2025a, kwonUnifiedFrameworkClassical2025, moreiraPrecisionBoundsMultiple2025, honmaInformationthermodynamicBoundsPrecision2026, singhQuantumThermodynamicsLimit2026, tojoThermodynamicUncertaintyRelation2026a,  yunokiKineticUncertaintyRelation2026, yunokiHeisenbergScalingManyBody2026, honmaThermodynamicUncertaintyRelation2026, singhQuantumKineticUncertainty2026}. These can be used to analyze the precision and cost of quantum clocks. In these contexts, quantum advantage have been reported in the precision achievable at a given cost and the cost required to achieve a given precision. This raises the question of which design principles and models enable quantum clocks to surpass the fundamental classical limits on precision and efficiency, and which designs and models make it impossible to surpass these limits.

Although the influence of quantumness on precision limits have been studied, existing TURs and KURs for continuous measurement suffer from a critical flaw. Specifically, derivations often rely on the quantum Cram\'er-Rao inequality or quantum geometry to bound the relative variance on the left hand side using the quantum Fisher information (QFI) of the joint system comprising the system and the environment, which stores the measurement outcomes \cite{hasegawaQuantumThermodynamicUncertainty2020, hasegawaThermodynamicUncertaintyRelation2022, hasegawaUnifyingSpeedLimit2023, nakajimaSymmetriclogarithmicderivativeFisherInformation2023, heEffectMeasurementBackaction2023, hasegawaThermodynamicConcentrationInequalities2024, nishiyamaExactSolutionQuantum2024, prechRoleQuantumCoherence2025, vanvuFundamentalBoundsPrecision2025, yunokiQuantumSpeedLimit2025a, honmaInformationthermodynamicBoundsPrecision2026, singhQuantumThermodynamicsLimit2026, yunokiKineticUncertaintyRelation2026, yunokiHeisenbergScalingManyBody2026, honmaThermodynamicUncertaintyRelation2026, singhQuantumKineticUncertainty2026}. This QFI contains information about the dynamics of the joint system. In TURs and KURs for continuous measurement, observables are constructed solely from measurement outcomes on the environment, without using measurement outcomes on the system. Consequently, these bounds are generally not tight and cannot be saturated, regardless of the measurement basis or how the observable is constructed. Therefore, these bounds cannot establish design principles for quantum clocks. 

In this work, we derive a new KUR for continuous measurement using the QFI of the environment. Here, we focus on the KUR rather than the TUR, as it allows a direct comparison with the classical limit and has been used to investigate how coherence affect precision limits \cite{hasegawaQuantumThermodynamicUncertainty2020, nishiyamaExactSolutionQuantum2024, prechRoleQuantumCoherence2025, singhQuantumKineticUncertainty2026}. We show that the newly derived KUR is always tighter than the existing KUR. We also show that existing KUR can become arbitrarily loose and fail to provide valid design principles. Although some existing quantum TURs and KURs are derived using classical Fisher information, these derivations fix the measurement basis and the observable \cite{vanvuThermodynamicsPrecisionMarkovian2022, moreiraPrecisionBoundsMultiple2025, tojoThermodynamicUncertaintyRelation2026a}. Our new bound based on the environmental QFI can always be saturated in principle with a suitable continuous measurement and choice of observable. Using the KUR, we derive exact analytical solutions that identify design principles for achieving quantum advantage in quantum clocks, as well as designs that necessarily perform below the classical limit (see see \Fref{fig_quantum_clock_introduction}(b)). These results provide concrete guidance for quantum clock design. We further demonstrate numerically that quantum clocks designed according to these principles can indeed surpass the classical limit, and also examine cases in which their performance falls below it.

\paragraph{Setup.---}
We consider a quantum clock described by a Markovian open quantum system. Its density operator $\rho(t)$ obeys the Lindblad equation \cite{goriniCompletelyPositiveDynamical1976a,lindbladGeneratorsQuantumDynamical1976}
\begin{equation}
    \dot\rho(t)=\mathcal L\rho(t)
    =-i[H,\rho(t)]+\sum_{k}\mathcal D[L_k]\rho(t),
    \label{eq_setup_lindblad}
\end{equation}
where $\mathcal D[L]\rho=L\rho L^\dagger-\{L^\dagger L,\rho\}/2$ and $\hbar=1$. The Hamiltonian $H$ generates unitary evolution, and the jump operators $L_k$ characterize dissipation. The continuously measured system is described by a stochastic trajectory $\rho_c(t)$ conditioned on the measurement record. Averaging over the records recovers $\rho(t)=\mathbb E[\rho_c(t)]$. This description is called an unraveling of the Lindblad equation \cite{Wiseman_Milburn_2009,landiCurrentFluctuationsOpen2024}.

The most typical example is jump unraveling, which describes the process of jump measurements such as photon detection. The Kraus operators describing the measurement during an infinitesimal interval $dt$ are
\begin{equation}
    M_0=\mathbb I-iH_{\mathrm{eff}}dt,
    \qquad M_k=\sqrt{dt}\,L_k,
    \label{eq_setup_kraus}
\end{equation}
where $H_{\mathrm{eff}}=H-i\sum_kL_k^\dagger L_k/2$. The outcome $0$ means no jump is detected, while $k\geq 1$ means the $k$-th jump is detected. Outcome $z$ occurs with probability $p_z=\operatorname{Tr}[M_z\rho_c(t)M_z^\dagger]$ and updates the state to $M_z\rho_c(t)M_z^\dagger/p_z$. Let $dN_k(t)$ be 1 if a jump in channel $k$ is detected in $dt$, and 0 otherwise. Its conditional mean is $\mathbb E[dN_k(t)|\rho_c(t)]=\operatorname{Tr}[L_k^\dagger L_k\rho_c(t)]dt$. We define the counting observable
\begin{equation}
    N(\tau)=\sum_k\nu_k\int_0^\tau dN_k(t),
    \label{eq_setup_count}
\end{equation}
where $\nu_k$ are real weights.

Another common choice is diffusive unraveling, which describes homodyne detection and continuous Gaussian measurement. The stochastic trajectory $\rho_c(t)$ obeys
\begin{equation}
    d\rho_c=\mathcal L\rho_c\,dt
    +\sum_k\mathcal H[e^{-i\phi_k}L_k]\rho_c\,dW_k,
    \label{eq_setup_diffusive}
\end{equation}
where $\mathcal H[R]\rho=R\rho+\rho R^\dagger-\operatorname{Tr}[(R+R^\dagger)\rho]\rho$, and $\phi_k$ correspond to the local oscillator phases. The Wiener increments $dW_k$ satisfy $\mathbb E[dW_k]=0$ and $dW_kdW_l=\delta_{kl}dt$. The measured current and their integrated observable are
\begin{equation}
    dY_k(t)=\operatorname{Tr}[(e^{-i\phi_k}L_k+e^{i\phi_k}L_k^\dagger)\rho_c(t)]dt
    +dW_k(t),\label{eq_setup_homodyne_record}
\end{equation}
\begin{equation}
    Y(\tau)=\sum_k\nu_k\int_0^\tau dY_k(t),
    \label{eq_setup_diffusive_observable}
\end{equation}
respectively. The Kraus-operator description of a diffusive unraveling can be obtained from a jump unraveling by applying the transformation
$$
L_k \rightarrow L_k+\alpha_k I,
H \rightarrow H-\frac{i}{2}\sum_k
\left(\alpha_k^*L_k-\alpha_kL_k^\dagger\right),
$$
where $\alpha_k$ are complex numbers, and then taking the limit of large $|\alpha_k|$. The Lindblad  equation remains invariant under this transformation.

We briefly review the derivation of the quantum TUR and KUR using the QFI of the system and environment. Many existing quantum TURs and KURs are derived using essentially this approach \cite{hasegawaQuantumThermodynamicUncertainty2020, hasegawaThermodynamicUncertaintyRelation2022, hasegawaUnifyingSpeedLimit2023, nakajimaSymmetriclogarithmicderivativeFisherInformation2023, heEffectMeasurementBackaction2023, hasegawaThermodynamicConcentrationInequalities2024, nishiyamaExactSolutionQuantum2024, prechRoleQuantumCoherence2025, vanvuFundamentalBoundsPrecision2025, yunokiQuantumSpeedLimit2025a, honmaInformationthermodynamicBoundsPrecision2026, singhQuantumThermodynamicsLimit2026, yunokiKineticUncertaintyRelation2026, yunokiHeisenbergScalingManyBody2026, honmaThermodynamicUncertaintyRelation2026, singhQuantumKineticUncertainty2026}. Let $|\psi_0\rangle$ be the initial state of the system, and let $H_\theta$ and $L_{k,\theta}$ denote the Hamiltonian and jump operators perturbed by a parameter $\theta$, with $\theta=0$ corresponding to the original dynamics. Writing the corresponding Kraus operators as $M_{z,\theta}$, the following continuous matrix product state (cMPS) encodes the composite dynamics of the continuous measurement process \cite{gammelmarkFisherInformationQuantum2014a}:
\begin{equation}
\begin{split}
    |\Psi_\theta(\tau)\rangle
    =\lim_{n\to\infty}\sum_{\boldsymbol z}
    &M_{z_n,\theta}\cdots M_{z_1,\theta}|\psi_0\rangle
    \otimes|\boldsymbol z\rangle_E,
\end{split}
    \label{eq_setup_cmps}
\end{equation}
where $dt=\tau/n$ and $\boldsymbol z=(z_1,\ldots,z_n)$. The orthonormal environment states $|\boldsymbol z\rangle_E$ encode the possible records. The cMPS describes the composite system, encoding both the system dynamics generated by the Kraus operators and the measurement outcomes in the environment. The QFI of this composite state is
\begin{equation}
\begin{split}
    \mathcal I_{SE}(\theta,\tau)=4\bigl[
    &\langle\partial_\theta\Psi_\theta|\partial_\theta\Psi_\theta\rangle
    -|\langle\Psi_\theta|\partial_\theta\Psi_\theta\rangle|^2\bigr].
\end{split}
    \label{eq_setup_joint_qfi}
\end{equation}
For an observable $\Theta$ constructed from the measurement record, including $N(\tau)$ and $Y(\tau)$, we define
\begin{equation}
    \mathcal N^2:= \operatorname{Var}[\Theta],
    \qquad
    \mathcal S:= \left.\partial_\theta\langle\Theta\rangle_\theta\right|_{\theta=0}.
    \label{eq_setup_noise_signal}
\end{equation}
As we show below, $\mathcal{S}$ is related to the mean of the observable. Here, $\mathrm{Var}[\cdot]$ denotes the variance, and $\langle\cdot\rangle_\theta$ denotes the average for the perturbed dynamics. Considering the generalized quantum Cram\'er-Rao inequality \cite{hottaQuantumEstimationLocal2004} for estimating $\theta$ and evaluating it at $\theta=0$, we obtain
\begin{equation}
    \frac{\mathcal N^2}{\mathcal S^2}
    \geq\frac{1}{\mathcal I_{SE}(0,\tau)}.
    \label{eq_setup_qcr}
\end{equation}
Suitable choices of the perturbation parameters relate the QFI to entropy production or dynamical activity 
Depending on how the perturbation parameter is introduced, the QFI can be related to entropy production or dynamical activity, and lead to TURs or KURs, respectively.

In particular, for the KUR derived in Refs.~\cite{hasegawaQuantumThermodynamicUncertainty2020, hasegawaUnifyingSpeedLimit2023, nakajimaSymmetriclogarithmicderivativeFisherInformation2023, hasegawaThermodynamicConcentrationInequalities2024, nishiyamaExactSolutionQuantum2024}, we use
\begin{equation}
    H_\theta=(1+\theta)H,\qquad
    L_{k,\theta}=\sqrt{1+\theta}\,L_k.
    \label{eq_setup_time_scaling}
\end{equation}
For jump unraveling, the parametrization above gives $\mathcal S=\tau\partial_\tau\langle N(\tau)\rangle$ which reduces to $\mathcal S=\langle N(\tau)\rangle$ in the stationary state. This is the quantity appearing in the classical KUR in \Eref{eq_classical_uncertainty}. For diffusive unraveling, we have $\mathcal S=\tau\partial_\tau\langle Y(\tau)\rangle-\langle Y(\tau)\rangle/2$ (see Supplemental Material~\cite{SM_note} for the derivation),
which reduces to $\mathcal S=\langle Y(\tau)\rangle/2$ in the stationary state. Thus, $\mathcal S$ is a quantity related to the mean of the observable. Defining $\mathcal B_{SE}(\tau):=\mathcal I_{SE}(0,\tau)$, we obtain \cite{nakajimaSymmetriclogarithmicderivativeFisherInformation2023,nishiyamaExactSolutionQuantum2024}
\begin{equation}
    \mathcal B_{SE}(\tau)=\mathcal A(\tau)+C(\tau),
    \label{eq_setup_joint_activity}
\end{equation}
where $\mathcal A(\tau)=\int_0^\tau dt\sum_k\operatorname{Tr}[L_k\rho(t)L_k^\dagger]$ is the dynamical activity, which represents the mean total number of jumps. The correction $C(\tau)$ describes the contribution from coherent dynamics generated by the Hamiltonian (see \Eref{eq_end_conventional_C} of Appendix A for its expression). It vanishes for $H=0$, in which case the KUR for jump unraveling takes the same form as the classical KUR. Thus, $C(\tau)$ represents the quantum contribution to the bound.
Therefore, a larger $\mathcal B_{SE}(\tau)=\mathcal A(\tau)+C(\tau)$ allows higher precision.

Because the right hand side of \Eref{eq_setup_qcr} uses $\mathcal I_{SE}$, it provides the optimal lower bound when all measurements on the composite system are allowed, including measurements on the system, on the environment, and joint measurements across both. Continuous measurement, however, involves only measurements on environment. The bound therefore includes information inaccessible to these measurements and is generally loose and unsaturable. Later, we show that it is possible to naturally construct examples where $\mathcal B_{SE}$ can be made arbitrarily large without yielding high precision. Consequently, it does not provide design principles for quantum systems with high precision.

\paragraph{KUR based on environmental QFI.---}
The QFI of the emitted field characterizes the information available to measurements on that field \cite{yangEfficientInformationRetrieval2023}. We therefore formulate the KUR for continuous measurements directly in terms of the environmental state of the cMPS in \Eref{eq_setup_cmps},
$\rho_{E,\theta}(\tau)=\operatorname{Tr}_S[|\Psi_\theta(\tau)\rangle\langle\Psi_\theta(\tau)|]$.
We denote its QFI by $\mathcal I_E(\theta,\tau)$. Using the same perturbation as in \Eref{eq_setup_time_scaling}, we define $\mathcal B_E(\tau):=\mathcal I_E(0,\tau)$.

For an observable $\Theta$ constructed from the continuous measurement record, applying the quantum Cram\'er-Rao inequality as before, with $\rho_{E,\theta}$, we obtain
\begin{equation}
    \frac{\mathcal N^2}{\mathcal S^2}
    \geq\frac{1}{\mathcal B_E(\tau)}
    \label{eq_environment_kur}
\end{equation}
Since $\mathcal B_E \leq \mathcal B_{SE}$ follows from the monotonicity of the QFI, this KUR is always at least as tight the conventional KUR based on $\mathcal B_{SE}$. Furthermore, this bound is saturable for a suitable choice of continuous measurement and observable, although their explicit form remains unknown.

To evaluate $\mathcal B_E$, we use the variational method of Ref.~\cite{escherQuantumMetrologicalLimits2012}, which obtains the QFI of a system by minimizing the QFI of its purifications. Here, we exchange the roles of the system and environment. 
The key point is that the QFI $\mathcal I_E(\theta,\tau)$ of $\rho_{E,\theta}(\tau)$ cannot exceed the QFI of any of its purifications. The cMPS $|\Psi_\theta(\tau)\rangle$ is one such purification. By the unitary freedom of purification, any other purification $|\Phi_\theta(\tau)\rangle$ on the same composite system can be written as
\begin{equation}
|\Phi_\theta(\tau)\rangle
=(U_{S,\theta}\otimes\mathbb I_E)|\Psi_\theta(\tau)\rangle,
\end{equation}
where $U_{S,\theta}$ is a unitary acting on the system \cite{Nielsen_Chuang_2010}. Minimizing the QFI of these purifications over $U_{S,\theta}$ gives $\mathcal I_E(\theta,\tau)$, following the variational approach of Ref.~\cite{yangEfficientInformationRetrieval2023}. Thus, we have
\begin{equation}
\mathcal B_E(\tau)
=\min_{U_{S,\theta}}\mathcal I_{SE}^{(U)}(0,\tau)
\leq\mathcal B_{SE}(\tau),
\end{equation}
where $\mathcal I_{SE}^{(U)}$ denotes the QFI of $|\Phi_\theta(\tau)\rangle$. This minimization removes information that depends on the purification rather than the environment state.

The result takes the form
\begin{equation}
    \mathcal B_E(\tau)=\mathcal A(\tau)+J(\tau),
    \qquad J(\tau)=C(\tau)-\Delta(\tau),
    \label{eq_environment_activity}
\end{equation}
where $\Delta(\tau):=\mathcal B_{SE}(\tau)-\mathcal B_E(\tau)$.
The explicit expressions for $J(\tau)$ and $\Delta(\tau)$ and their derivation are given in the End Matter. These are composed solely of operators on the system. The precision limit is determined by the sum of the dynamical activity $\mathcal{A}(\tau)$ and the quantum contribution $J(\tau)$. The expression for $\Delta(\tau)$ also directly shows that $\Delta(\tau)\geq0$, confirming that this provides a tighter bound than the conventional bound based on $B_{SE}$. It is $J(\tau)$, not $C(\tau)$, which is the quantum contribution of $B_{SE}$, that determines whether the classical bound can be outperformed. 
In Supplemental Material~\cite{SM_note}, we also verified numerically that $\mathcal B_E(\tau)=\mathcal I_E(0,\tau)$, $\mathcal B_{SE}(\tau)=\mathcal I_{SE}(0,\tau)$, and $\mathcal B_E(\tau)\leq\mathcal B_{SE}(\tau)$.

We show quantitatively why the newly derived KUR is essentially needed. As shown below, we can easily construct situations in which the conventional KUR using $\mathcal B_{SE}$ becomes arbitrarily loose without changing the output of continuous measurement. Thus, clock design based on $\mathcal B_{SE}$ can be misleading.

\textit{Proposition 1.} Consider a Hamiltonian $H(\omega)=H_0+\omega Q$, where $H_0$ and $Q$ are Hermitian, $\omega$ is a real parameter, and the jump operators are independent of $\omega$. If $[Q,H_0]=[Q,L_k]=0$ for all $k$ and the initial state is not an eigenstate of $Q$, then $\mathcal B_{SE}(\tau;\omega)$ grows without bound as $\omega\to\infty$ at any $\tau>0$, whereas the output distribution of any continuous measurement and $\mathcal B_E(\tau;\omega)$ are independent of $\omega$. 

The proof and the exact dependence of $\mathcal B_{SE}$ on $\omega$ are provided in Supplemental Material~\cite{SM_note}. The added term $\omega Q$ increase the information in the composite state without increasing the information that can be used to improve precision. Consequently, $1/\mathcal B_{SE}$ can approach zero without improving the precision of any observable constructed from the measurement record. From the perspective of clock design, Proposition 1 helps identify controls that do not contribute to precision.

An example is a three level atom with one dark state, described by the following Hamiltonian and jump operator, respectively \cite{mattioliClassicalQuantumRydberg2015}:
\begin{equation}
    H(\omega)=\frac{\Omega}{2}(|e\rangle\langle g|+|g\rangle\langle e|)
    +\omega|d\rangle\langle d|,
    L=\sqrt\gamma\,|g\rangle\langle e|, 
    \label{eq_environment_dark_model}
\end{equation}
where $\Omega$ is the Rabi frequency and $\gamma$ is the decay rate.
Here, the initial state is $|\psi_0\rangle=\sqrt{1-q}|g\rangle+\sqrt q|d\rangle$, with $0<q<1$. The level $|d\rangle$ is neither driven nor coupled to the emitted field. With $Q=|d\rangle\langle d|$, the conditions of Proposition 1 are satisfied, and we obtain \cite{SM_note}
\begin{equation}
\begin{split}
    \mathcal B_{SE}(\tau;\omega)
    &=\mathcal B_{SE}(\tau;0)+4q(1-q)\omega^2\tau^2,\\
    \mathcal B_E(\tau;\omega)&=\mathcal B_E(\tau;0).
\end{split}
    \label{eq_environment_dark_activities}
\end{equation}
Note that $\mathcal B_E$ does not depend on $\omega$.

\begin{figure}[t]
    \centering
    \includegraphics[width=\linewidth]{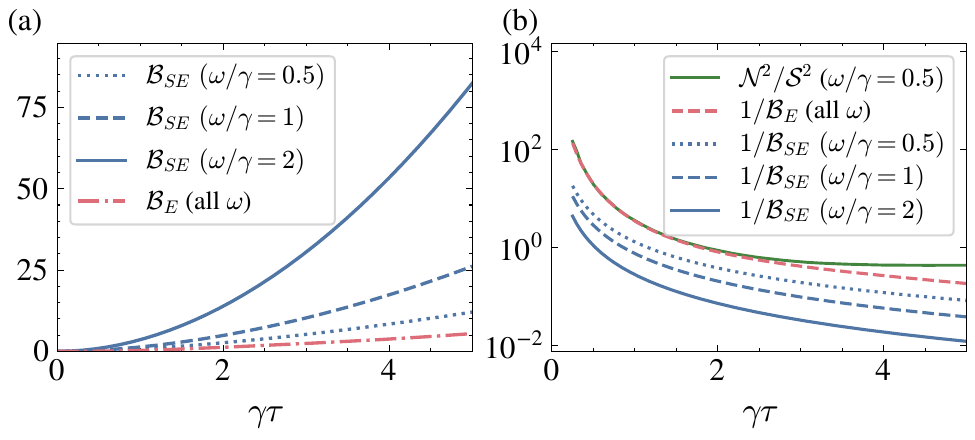}
    \caption{Numerical simulations of the three level model with a dark state in \Eref{eq_environment_dark_model}, with $q=1/4$ and $\Omega/\gamma=1$. (a) $\mathcal B_{SE}$ for $\omega/\gamma=0.5,1,2$ (blue dotted, dashed, and solid lines) and $\mathcal B_E$, common to all three values (red), plotted against time. (b) The green curve shows $\mathcal N^2/\mathcal S^2$ for photon counting, estimated from $10^5$ quantum jump trajectories at $\omega/\gamma=0.5$. Its exact value is independent of $\omega$. The blue curves show the lower bounds $1/\mathcal B_{SE}$ for the three values of $\omega$, with the same line styles as in (a). The red curve shows the newly derived lower bounds $1/\mathcal B_E$, which is independent of $\omega$.}
    \label{fig_environment_dark}
\end{figure}

\FFref{fig_environment_dark} shows numerical results for this model. In \Fref{fig_environment_dark}(a), we plot $\mathcal B_E$ and $\mathcal B_{SE}$ against time for different values of $\omega$. While $\mathcal B_E$ is independent of $\omega$, $\mathcal B_{SE}\geq\mathcal B_E$ and increases with $\omega$. \FFref{fig_environment_dark} (b) compares the two lower bounds with $\mathcal N^2/\mathcal S^2$ obtained from jump measurements, shown in green. Both $\mathcal N^2/\mathcal S^2$ and our lower bound $1/\mathcal B_E$ are independent of $\omega$. Our bound constrains the ratio more tightly, whereas the conventional bound $1/\mathcal B_{SE}$ becomes progressively looser as $\omega$ increases. Thus, the conventional bound can be misleading, since the $\tau^2$ term in $\mathcal B_{SE}$ in \Eref{eq_environment_dark_activities} may suggest that $\mathcal N^2/\mathcal S^2$ can decrease as $1/\tau^2$, even though this scaling is not attainable through continuous measurements.

In quantum metrology, where information is read out from the system itself, the dark states can help improve sensitivity \cite{dallatorreDissipativePreparationSpin2013}. However, for quantum clocks based on continuous measurements of the environment, information inaccessible from the measurement record does not contribute to precision. The conventional KUR using $\mathcal B_{SE}$ does not distinguish this information from accessible information, whereas our KUR using $\mathcal B_E$ makes this distinction.

\paragraph{Design principles for quantum advantage.}
Our KUR shows that the quantum contribution to clock precision is determined by $J(\tau)$. When $J(\tau)=0$, it reduces to the classical KUR in \Eref{eq_classical_uncertainty}. At the same cost $\mathcal A(\tau)$, $J(\tau)>0$ allows precision beyond the classical limit, whereas $J(\tau)<0$ imposes a precision limit strictly worse than the classical limit. 
Thus, the sign of $J(\tau)$ provides a general criterion for designing efficient and precise quantum clocks. Below, we derive concrete design principles for typical forms of jump operators, namely Pauli-, ladder-, and reset-type operators. We then present conditions under which $J(\tau)$ becomes negative.

We first consider jump operators of the form $L_k=\sqrt{\gamma_k}\sigma_k$, where $\sigma_k$ are Pauli operators with $k=x,y,z$, or, more generally, $L_k=\sqrt{\gamma_k}U_k$, where $U_k$ are unitary operators and $\gamma_k\geq0$. The following proposition holds.

\textit{Proposition 2.} Let $G=\sum_kL_k^\dagger L_k$. If
\begin{equation}
    [G,H]=0,\quad [G,L_k]=\lambda_kL_k,\quad [G,\rho(0)]=0,
    \label{eq_design_commuting_activity}
\end{equation}
for real $\lambda_k$, then $J(\tau)\geq0$ for $\tau>0$.

\begin{figure}[t]
    \centering
    \includegraphics[width=\linewidth]{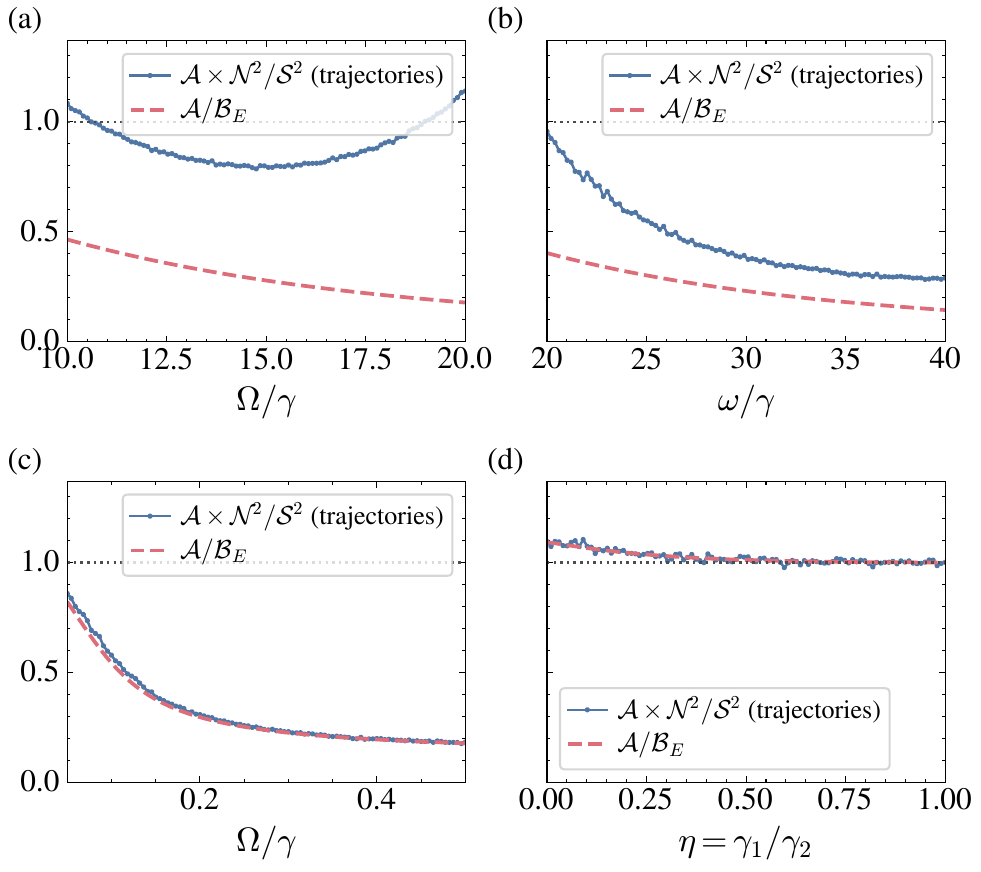}
    \caption{Numerical simulations of the KUR for models satisfying the respective design principles. Blue solid curves show $\mathcal A\mathcal N^2/\mathcal S^2$, with variances evaluated from $10^5$ trajectories. Red dashed curves show the lower bound $\mathcal A/\mathcal B_E$. The dynamical activity is fixed at $\mathcal A(\tau)=0.1$. The dotted line marks the classical limit, 1. (a) Results for the model in \Eref{eq_design_pauli_model}, plotted against $\Omega/\gamma$ at $\gamma\tau=0.1$. The observable is the integrated homodyne current $Y(\tau)$ measured with local oscillator phase $\phi=0$. (b) Results for the model in \Eref{eq_design_ladder_model}, plotted against $\omega/\gamma$ at $\gamma\tau=-\ln0.9$. The observable $\Theta(\tau)$ is the photon count measured after an initially empty receiver cavity with $\kappa/\gamma=20$ and $\omega_c/\gamma=10$. (c) Results for the model in \Eref{eq_design_reset_model}, plotted against $\Omega/\gamma$. The observable is $N(\tau)$. The observation time $\tau$ is chosen at each point so that $\mathcal A(\tau)=0.1$. (d) Results for the model in \Eref{eq_design_negative_model}, plotted against $\eta=\gamma_1/\gamma_2$, with $\gamma_2=\gamma$, $\omega/\gamma=1$, and $\tau=0.2/[\gamma(1+\eta)]$. The observable is $N(\tau)$.}
    \label{fig_design_principles}
\end{figure}

The jump operators considered here satisfy $G=(\sum_k\gamma_k)\mathbb I$. Thus, the sufficient conditions in \Eref{eq_design_commuting_activity} hold for any Hamiltonian and pure initial state.
The proof are given in Supplemental Material~\cite{SM_note}. For example, the following model with Rabi oscillations and dephasing satisfies these conditions:
\begin{equation}
    H=\frac{\Omega}{2}\sigma_x, L=\sqrt\gamma\,\sigma_z,|\psi_0\rangle=\frac{|g\rangle+i|e\rangle}{\sqrt2},
    \label{eq_design_pauli_model}
\end{equation}
where $|e\rangle$ and $|g\rangle$ denote the excited and ground states, respectively, and $\sigma_x=|g\rangle\langle e|+|e\rangle\langle g|$ and $\sigma_z=|e\rangle\langle e|-|g\rangle\langle g|$, with $\Omega,\gamma>0$. 
\FFref{fig_design_principles}(a) shows the numerical results for this model. We use the integrated homodyne current $Y(\tau)$ defined in \Eref{eq_setup_diffusive_observable} as the observable. At fixed cost $\mathcal A$, we plot $\mathcal A\mathcal N^2/\mathcal S^2$, with the variance evaluated from simulated trajectories, in blue and its lower bound $\mathcal A/\mathcal B_E$ in red against $\Omega/\gamma$. The dotted line at 1 represents the classical limit. Both curves fall below this line, showing that precision beyond the classical limit is achieved.

We next consider jump operators of the ladder form, which lower the state by one level in a system with $d$ levels. That is, we consider a Hamiltonian and jump operators of the form
\begin{equation}
    H=\sum_{n=0}^{d-1}h_n|n\rangle\langle n|,
    L_k=\sum_{n=1}^{d-1}\ell_{kn}|n-1\rangle\langle n|.
    \label{eq_design_ladder_general}
\end{equation}
We take the initial state to be $|\psi_0\rangle=|n_0\rangle$ and assume that each transition $n\to n-1$ for $1\leq n\leq n_0$ has a nonzero rate. The following proposition holds.

\textit{Proposition 3.} For \Eref{eq_design_ladder_general}, $J(\tau)\geq0$ for $\tau>0$, and
\begin{equation}
    J(\tau)>0
    \quad\Longleftrightarrow\quad
    h_0,h_1,\ldots,h_{n_0}\ \text{are not all equal}.
    \label{eq_design_ladder_positive}
\end{equation}

Thus, a nonzero energy difference between reachable levels is necessary and sufficient for $J(\tau)>0$ in this class. The proof is given in Supplemental Material~\cite{SM_note}. For example, the following two level atom with spontaneous emission satisfies this condition for $\omega\ne0$:
\begin{equation}
    H=\frac{\omega}{2}\sigma_z,\qquad
    L=\sqrt\gamma\,|g\rangle\langle e|,\qquad
    |\psi_0\rangle=|e\rangle.
    \label{eq_design_ladder_model}
\end{equation}
Here, $h_1-h_0=\omega$, so Proposition 3 gives $J(\tau)>0$.
\FFref{fig_design_principles}(b) shows the numerical results for this model. 
We use as the observable $\Theta(\tau)$ the number of photons detected after passing the emitted field through an initially empty receiver cavity. This unidirectional connection is described as a cascaded quantum system, with no feedback to the atom~\cite{carmichaelQuantumTrajectoryTheory1993,gardinerDrivingQuantumSystem1993, mirzaSinglephotonTimedependentSpectra2013}. The cavity frequency $\omega_c$ and decay rate $\kappa$ are fixed during the virtual perturbation, and $\mathcal A$ and $\mathcal B_E$ refer to the atom alone. Here, $\mathcal S=(\tau\partial_\tau-\kappa\partial_\kappa-\omega_c\partial_{\omega_c})\langle\Theta(\tau)\rangle$ \cite{SM_note}. 
As in panel (a), \Fref{fig_design_principles}(b) plots $\mathcal A\mathcal N^2/\mathcal S^2$ in blue and $\mathcal A/\mathcal B_E$ in red at fixed cost $\mathcal A$, now against $\omega/\gamma$. Both curves lie below the dotted line at 1 throughout the range shown, demonstrating precision beyond the classical limit.

Finally, we consider a system with an arbitrary Hamiltonian and a single jump operator $L=|r\rangle\langle v|$, where $|r\rangle$ is normalized and $\langle v|$ includes the rate amplitude. Every jump resets the system to the same state $|r\rangle$. We take $|\psi_0\rangle=|r\rangle$. The conditional jump rate at time $u$ after the last reset is $h(u)=\|Le^{-iH_{\mathrm{eff}}u}|r\rangle\|^2/\|e^{-iH_{\mathrm{eff}}u}|r\rangle\|^2$, which is known as the hazard rate.
The following proposition holds.

\textit{Proposition 4.} If $h(u)>0$ and $h'(u)\geq0$ for $0<u<\tau$, then $J(\tau)\geq0$. Furthermore, $J(\tau)>0$ if $h'(u)>0$ on an interval within $(0,\tau)$ that can be reached without a jump with nonzero probability.

Thus, a conditional jump rate that increases with the time since the reset gives a sufficient condition for $J(\tau)>0$. The proof is given in Supplemental Material~\cite{SM_note}. For example, the following model of a resonantly driven two level atom satisfies this condition for $0<\Omega\leq\gamma/2$:
\begin{equation}
    H=\frac{\Omega}{2}\sigma_x,\qquad
    L=\sqrt\gamma\,|g\rangle\langle e|,\qquad
    |\psi_0\rangle=|g\rangle.
    \label{eq_design_reset_model}
\end{equation}
In this parameter range, $h'(u)>0$ for all $u>0$, so Proposition 4 gives $J(\tau)>0$ \cite{SM_note}.
\FFref{fig_design_principles}(c) shows the numerical results for this model. We use the counting observable $N(\tau)$ defined in \Eref{eq_setup_count}. As in panels (a) and (b), we plot $\mathcal A\mathcal N^2/\mathcal S^2$ in blue and $\mathcal A/\mathcal B_E$ in red at fixed cost $\mathcal A$, against $\Omega/\gamma$. The observation time is chosen at each point to keep $\mathcal A$ fixed. Both curves lie below the dotted line at 1, showing that precision beyond the classical limit is achieved.

We next consider design principles under which quantum clocks have worse precision limit than the classical limit at a fixed cost $\mathcal A$. The following proposition holds.

\textit{Proposition 5.} If $[H,L_k]=0$ for every $k$, then $J(\tau)\leq0$ for $\tau>0$. In addition, if $H$ and all $L_k$ are diagonal in a common orthonormal basis, then $J(\tau)<0$ if and only if the pure initial state is not an eigenstate of $G=\sum_kL_k^\dagger L_k$.

The proof is given in Supplemental Material~\cite{SM_note}. Noncommutation of $H$ with at least one $L_k$ is necessary for $J(\tau)>0$. The negative $J(\tau)$ impose a precision limit strictly worse than the classical limit. For example, consider the following model of two quantum dots monitored by a point contact~\cite{goanContinuousQuantumMeasurement2001}:
\begin{equation}
\begin{split}
    &H=\frac\omega2(|2\rangle\langle2|-|1\rangle\langle1|),L=\sqrt{\gamma_1}|1\rangle\langle1|+\sqrt{\gamma_2}|2\rangle\langle2|,\\
    &|\psi_0\rangle=\frac{|1\rangle+|2\rangle}{\sqrt2}.
\end{split}
    \label{eq_design_negative_model}
\end{equation}
Here, $\gamma_1,\gamma_2\geq0$ are the counting rates for the two states. Since $G=\gamma_1|1\rangle\langle1|+\gamma_2|2\rangle\langle2|$, the initial state is not an eigenstate of $G$ when $\gamma_1\ne\gamma_2$. Proposition 5 therefore gives $J(\tau)<0$ in this case, whereas $J(\tau)=0$ when the rates are equal. \FFref{fig_design_principles}(d) shows the numerical results for this model. We use the counting observable $N(\tau)$ defined in \Eref{eq_setup_count}. As in panels (a), (b), and (c), we plot $\mathcal A\mathcal N^2/\mathcal S^2$ in blue and $\mathcal A/\mathcal B_E$ in red at fixed cost $\mathcal A$, against $\eta=\gamma_1/\gamma_2$. The lower bound is strictly above the dotted line at 1 for $0\leq\eta<1$, so no choice of continuous measurement and observable can surpass the classical precision limit. At $\eta=1$, the lower bound returns to the classical value.

\paragraph{Discussion and conclusion.}
In this Letter, we derived a tighter and more useful KUR for continuous measurement using the environmental QFI. We used this KUR to identify design principles for quantum clocks that surpass the classical limits on precision and efficiency, as well as those that cannot surpass these limits. Numerical simulations demonstrated these behaviors in concrete models. Many existing TURs and KURs for continuous measurement are loose because they include information inaccessible to the measurement record. The framework presented here can be used in future studies to derive tight KURs that can, in principle, be saturated by a suitable measurement and observable.

Limits on quantum clock precision have been studied using entropy production \cite{baratoCostPrecisionBrownian2016, erkerAutonomousQuantumClocks2017, milburnThermodynamicsClocks2020b, pearsonMeasuringThermodynamicCost2021} or, as in this work, dynamical activity \cite{meierFundamentalAccuracyResolutionTradeOff2023, heEffectMeasurementBackaction2023, prechOptimalTimeEstimation2025}. In some situations, dynamical activity can be interpreted as a measure of the emitted energy or the burden on the system. Achieving high precision with low activity is therefore desirable when designing quantum clocks. Moreover, approaches based on dynamical activity do not require local detailed balance condition, an assumption whose validity depends on the physical setting, and thus allows a broader discussion. On the other hand, extending our framework to entropy production would allow us to examine quantum clock design from a more thermodynamic perspective.

A better understanding of quantum clocks may also help clarify the limits of quantum control and quantum computation \cite{xuerebImpactImperfectTimekeeping2023, meierAutonomousQuantumProcessing2026}. Furthermore, clocks with extremely high precision are expected to contribute to the discovery of new physics \cite{rosenbandFrequencyRatioHg2008, dereviankoHuntingTopologicalDark2014}.

\paragraph{Acknowledgments.---}
This work was supported by JSPS KAKENHI Grant No. JP26K02998, and JST SPRING, Grant Number JPMJSP2108. The authors used OpenAI ChatGPT (GPT-6 Astra) under their direction to assist with simulation code generation, mathematical calculation, and manuscript organization. All resulting code, calculations, and text were reviewed and verified by the authors, who take full responsibility for the work.


%

\setcounter{equation}{0}
\renewcommand{\theequation}{A\arabic{equation}}
\renewcommand{\theHequation}{appendix.\arabic{equation}}
\onecolumngrid
\section*{End Matter}
\twocolumngrid
\paragraph*{Appendix A: Derivation and Expression of $\mathcal B_E(\tau)$.---}
The analytical expression of $\mathcal{B}_{SE}(\tau)$ is expressed as \Eref{eq_setup_joint_activity}. Specifically, the correction term $C(\tau)$ is given by \cite{nakajimaSymmetriclogarithmicderivativeFisherInformation2023, nishiyamaExactSolutionQuantum2024}
\begin{equation}
    C(\tau)=8\operatorname{Re}\int_0^\tau dt\int_0^t ds\,
    \operatorname{Tr}[H_{\mathrm{eff}}^\dagger\check H(t-s)\rho(s)]-4\mathcal E(\tau)^2,
    \label{eq_end_conventional_C}
\end{equation}
where $\check H(t)=e^{t\mathcal L^\dagger}H$ and $\mathcal E(\tau)=\int_0^\tau dt\,\operatorname{Tr}[H\rho(t)]$. Here $\mathcal L^\dagger$ is the adjoint of the superoperator $\mathcal L$, acting on the system operator $\mathcal{O}$ as
\begin{equation}
    \mathcal L^\dagger \mathcal{O}
    =i[H,\mathcal{O}]+\sum_k\left(
    L_k^\dagger \mathcal{O} L_k-\frac12\{L_k^\dagger L_k,\mathcal{O}\}
    \right).
\end{equation}

We derive an analytical expression of $\mathcal B_E(\tau)$ using the variational method of Ref.~\cite{escherQuantumMetrologicalLimits2012} as described in the main text.

According to Ref.~\cite{escherQuantumMetrologicalLimits2012}, when we define $\Delta(\tau):=\mathcal B_{SE}(\tau)-\mathcal B_E(\tau)$, we obtain
\begin{equation}
    \Delta(\tau)=4\left[
    \operatorname{Tr}[\rho(\tau)q^2]
    -\bigl(\operatorname{Tr}[\rho(\tau)q]\bigr)^2
    \right],
    \label{eq_end_delta_variance}
\end{equation}
where $q$ is a Hermitian operator on the system satisfying
\begin{equation}
    \frac{\rho(\tau)q+q\rho(\tau)}{2}=Z(\tau).
    \label{eq_end_sylvester}
\end{equation}
Here $Z(t)=i[X(t)-X(t)^\dagger]/2$, and $X(t)$ is the system operator
\begin{equation}
    X(t)=\left.\operatorname{Tr}_E
    [|\partial_\theta\Psi_\theta(t)\rangle
    \langle\Psi_\theta(t)|]\right|_{\theta=0}.
    \label{eq_end_X}
\end{equation}
To evaluate $X(t)$, we introduce
\begin{equation}
    \mu_\theta(t)=\operatorname{Tr}_E
    [|\Psi_\theta(t)\rangle\langle\Psi_0(t)|].
\end{equation}
Then $\mu_0(t)=\rho(t)$ and $\partial_\theta\mu_\theta(t)|_{\theta=0}=X(t)$. The Kraus representation gives
\begin{equation}
\begin{split}
    \dot\mu_\theta={}&-i(1+\theta)H\mu_\theta+i\mu_\theta H+\sum_k\left[\sqrt{1+\theta}\,L_k\mu_\theta L_k^\dagger\right.\\
    &\left.\qquad-\frac{1+\theta}{2}L_k^\dagger L_k\mu_\theta
    -\frac12\mu_\theta L_k^\dagger L_k\right].
\end{split}
    \label{eq_end_cross_evolution}
\end{equation}
Differentiating at $\theta=0$ yields
\begin{equation}
    \dot X=\mathcal LX-iH\rho
    +\frac12\sum_k(L_k\rho L_k^\dagger-L_k^\dagger L_k\rho).
    \label{eq_end_X_evolution}
\end{equation}
Since the initial state is independent of $\theta$, $X(0)=0$. Solving this equation gives
\begin{equation}
    X(\tau)=\int_0^\tau ds\,e^{(\tau-s)\mathcal L}
    \biggl[-iH_{\mathrm{eff}}\rho(s)+\frac12\sum_kL_k\rho(s)L_k^\dagger\biggr].
    \label{eq_end_X_solution}
\end{equation}
Since $\bigl(e^{t\mathcal L}\mathcal{O}\bigr)^\dagger=e^{t\mathcal L}(\mathcal{O}^\dagger)$, taking $i(X-X^\dagger)/2$ therefore gives
\begin{equation}
    Z(\tau)=\frac12\int_0^\tau ds\,e^{(\tau-s)\mathcal L}
    [H_{\mathrm{eff}}\rho(s)+\rho(s)H_{\mathrm{eff}}^\dagger].
    \label{eq_environment_Z}
\end{equation}
Here and below, $\rho$, $Z$, and $\mathcal E$ without time arguments are evaluated at $\tau$. We now evaluate the two terms in \Eref{eq_end_delta_variance}. Taking the trace of \Eref{eq_end_sylvester} gives $\operatorname{Tr}(\rho q)=\operatorname{Tr}Z$. From trace preservation of $e^{t\mathcal{L}}$, we have
\begin{equation}
    \operatorname{Tr}Z
    =\int_0^\tau ds\,\operatorname{Tr}[H\rho(s)]
    =\mathcal E.
    \label{eq_end_Z_trace}
\end{equation}
In the eigenbasis $\rho=\sum_i p_i|i\rangle\langle i|$, \Eref{eq_end_sylvester} gives
\begin{equation}
    q_{ij}=\frac{2Z_{ij}}{p_i+p_j}\quad(p_i+p_j>0),
    \label{eq_end_q_elements}
\end{equation}
where $Z_{ij}=\langle i|Z|j\rangle$. The matrix elements $Z_{ij}$ vanish whenever $p_i=p_j=0$, so the corresponding elements of $q$ may be set to zero. We have
\begin{equation}
    \operatorname{Tr}(\rho q^2)=\sum_i p_i \langle i|q^2|i\rangle=\sum_i p_i \sum_j \langle i|q|j\rangle\langle j|q|i\rangle.
\end{equation}
Since $q$ is Hermitian,
\begin{equation}
\begin{split}
    \operatorname{Tr}(\rho q^2)
    &=\frac12\sum_{i,j}(p_i+p_j)|q_{ij}|^2\\
    &=2\sum_{i,j:p_i+p_j>0}\frac{|Z_{ij}|^2}{p_i+p_j}.
\end{split}
    \label{eq_end_q_second_moment}
\end{equation}
Substitution into \Eref{eq_end_delta_variance} yields
\begin{equation}
    \Delta=8\sum_{i,j:p_i+p_j>0}\frac{|Z_{ij}|^2}{p_i+p_j}
    -4\mathcal E^2.
    \label{eq_end_delta_spectral}
\end{equation}
Using $\operatorname{Tr}Z=\mathcal E$ and $\operatorname{Tr}\rho=1$, we can rewrite this as
\begin{equation}
    \Delta=8\sum_{i,j:p_i+p_j>0}
    \frac{|Z_{ij}-\mathcal E p_i\delta_{ij}|^2}{p_i+p_j}\geq0,
    \label{eq_end_delta_positive}
\end{equation}
which makes the nonnegativity explicit.

The first term of $C(\tau)$ in \Eref{eq_end_conventional_C} can also be expressed through $Z$. From \Eref{eq_environment_Z}, we obtain
\begin{equation}
\begin{split}
    \operatorname{Tr}[HZ(t)]
    =\frac12\int_0^t ds\,\operatorname{Tr}\bigl[&\check H(t-s)
    H_{\mathrm{eff}}\rho(s)\\
    &+\check H(t-s)\rho(s)H_{\mathrm{eff}}^\dagger\bigr].
\end{split}
\end{equation}
The two traces are complex conjugates. Hence,
\begin{equation}
    \operatorname{Tr}[HZ(t)]
    =\operatorname{Re}\int_0^t ds\,
    \operatorname{Tr}[H_{\mathrm{eff}}^\dagger\check H(t-s)\rho(s)],
    \label{eq_end_C_correspondence}
\end{equation}
so that $C(\tau)=8\int_0^\tau dt\,\operatorname{Tr}[HZ(t)]-4\mathcal E(\tau)^2$. Combining this with \Eref{eq_end_delta_spectral}, we obtain $\mathcal B_E(\tau)=\mathcal A(\tau)+J(\tau)$, where
\begin{equation}
    J(\tau)=8\int_0^\tau dt\,\operatorname{Tr}[HZ(t)]
    -8\sum_{i,j:p_i+p_j>0}
    \frac{|\langle i|Z(\tau)|j\rangle|^2}{p_i+p_j}.
    \label{eq_environment_J}
\end{equation}

\EEref{eq_end_sylvester} is in the form of a Lyapunov equation, there is a standard solution:
\begin{equation}
    q=2\int_0^\infty du\,e^{-u\rho}Ze^{-u\rho}.
    \label{eq_end_lyapunov_solution}
\end{equation}
Therefore, we can also find the same expression of $\Delta$ by solving this.
Multiplying \Eref{eq_end_sylvester} by $q$ and taking the trace gives $\operatorname{Tr}(\rho q^2)=\operatorname{Tr}(Zq)$. Together with $\operatorname{Tr}(\rho q)=\mathcal E$, this reduces \Eref{eq_end_delta_variance} to
\begin{equation}
\begin{split}
    \Delta&=4[\operatorname{Tr}(Zq)-\mathcal E^2]\\
    &=8\int_0^\infty du\,
    \operatorname{Tr}[Ze^{-u\rho}Ze^{-u\rho}]-4\mathcal E^2.
\end{split}
    \label{eq_end_delta_integral}
\end{equation}
In the eigenbasis of $\rho$,
\begin{equation}
    \operatorname{Tr}[Ze^{-u\rho}Ze^{-u\rho}]
    =\sum_{i,j}|Z_{ij}|^2e^{-u(p_i+p_j)}.
\end{equation}
Integrating over $u$ recovers \Eref{eq_end_delta_spectral}, and therefore the same expressions for $\Delta$.

\end{document}


\setcounter{equation}{0}
\setcounter{figure}{0}
\setcounter{table}{0}
\setcounter{page}{1}
\makeatletter
\renewcommand{\theequation}{S\arabic{equation}}
\renewcommand{\thefigure}{S\arabic{figure}}
\renewcommand{\thetable}{S\arabic{table}}
\renewcommand{\thesection}{S\arabic{section}}
\makeatother

\preprint{APS/123-QED}

\title{Supplemental Material for \\``Design Principles of Efficient and Precise Quantum Clocks''}

\author{Hayato Yunoki}
 \email{yunoki@biom.t.u-tokyo.ac.jp}
\affiliation{Department of Information and Communication Engineering, Graduate School of Information Science and Technology, The University of Tokyo, Tokyo 113-8656, Japan}

\author{Yoshihiko Hasegawa}%
 \email{hasegawa@biom.t.u-tokyo.ac.jp}
\affiliation{Department of Electrical Engineering and Information Systems, Graduate School of Engineering, The University of Tokyo, Tokyo 113-8656, Japan}

\newcommand{\refMainSignal}{(10) }
\newcommand{\refMainDarkModel}{(18)}
\newcommand{\refMainDarkActivities}{(19)}
\newcommand{\refMainLaddeerModel}{(22)}
\newcommand{\refMainLadderPanel}{3(b)}
\newcommand{\refMainResetModel}{(25)}

\maketitle

This Supplemental Material provides detailed derivations and additional numerical analyses supporting the results presented in the main text. Equations and figures in this document are numbered with the prefix S (e.g., Eq. (S1) or Fig. S1), while references without this prefix (e.g., Eq. (1) or Fig. 1) refer to the main text.

\section{Derivation of \texorpdfstring{$\mathcal S$}{S} for each unraveling}
We present expressions for $\mathcal S:=\left.\partial_\theta\langle\Theta\rangle_\theta\right|_{\theta=0}$, defined in Eq.~\refMainSignal of the main text, under two typical unraveling, jump unraveling and diffusive unraveling, together with their derivations. For $H_\theta=(1+\theta)H$ and $L_{k,\theta}=\sqrt{1+\theta}\,L_k$, the perturbed Lindblad superoperator is $\mathcal L_\theta=(1+\theta)\mathcal L$. The density operator evolving under the perturbed dynamics is $\rho_\theta(t)=\rho((1+\theta)t)$. 

For jump unraveling, the observable $N(\tau)=\sum_k\nu_k\int_0^\tau dN_k(t)$ obeys
\begin{equation}
\begin{split}
    \langle N(\tau)\rangle_\theta
    &=\int_0^\tau dt\sum_k\nu_k\operatorname{Tr}
    [L_{k,\theta}\rho_\theta(t)L_{k,\theta}^\dagger]\\
    &=(1+\theta)\int_0^\tau dt\sum_k\nu_k\operatorname{Tr}
    [L_k\rho((1+\theta)t)L_k^\dagger]\\
    &=\int_0^{(1+\theta)\tau}dt\sum_k\nu_k\operatorname{Tr}
    [L_k\rho(t)L_k^\dagger]\\
    &=\langle N((1+\theta)\tau)\rangle.
\end{split}
\end{equation}
Consequently,
\begin{equation}
    \mathcal S=\left.\partial_\theta\langle N(\tau)\rangle_\theta\right|_{\theta=0}=\tau\partial_\tau\langle N(\tau)\rangle.
\end{equation}

For diffusive unraveling, the mean observable satisfies
\begin{equation}
\begin{split}
    \langle Y(\tau)\rangle_\theta
    &=\sqrt{1+\theta}\int_0^\tau dt\sum_k\nu_k
    \operatorname{Tr}[(e^{-i\phi_k}L_k+e^{i\phi_k}L_k^\dagger)\rho((1+\theta)t)]\\
    &=(1+\theta)^{-1/2}\langle Y((1+\theta)\tau)\rangle.
\end{split}
\end{equation}
Note that the Wiener increments have zero mean and do not contribute to this expression. Consequently,
\begin{equation}
    \mathcal S=\partial_\theta\left.\langle Y(\tau)\rangle_\theta\right|_{\theta=0}=\tau\partial_\tau\langle Y(\tau)\rangle
    -\frac12\langle Y(\tau)\rangle.
\end{equation}
If the initial state is stationary, these quantities then reduce to $\mathcal S=\langle N(\tau)\rangle$ for jump unraveling and $\mathcal S=\langle Y(\tau)\rangle/2$ for diffusive unraveling.

\section{Comparison with independent calculations of the QFI}
To verify the analytical expressions for $\mathcal B_E(\tau)$ and $\mathcal B_{SE}(\tau)$ and the inequality $\mathcal B_E(\tau)\leq\mathcal B_{SE}(\tau)$, we compare them numerically with direct calculations of the QFI $\mathcal I_{SE}(0, \tau)$ and $\mathcal I_E(0, \tau)$ used to define them. We use an two-level atom driven by a classical laser field, whose Hamiltonian and jump operator are given by
\begin{equation}
    H=\nu|e\rangle\langle e|
    +\frac{\Omega}{2}(|e\rangle\langle g|+|g\rangle\langle e|),
    \qquad L=\sqrt{\kappa}|g\rangle\langle e|,
    \label{eq_sm_atom}
\end{equation}
respectively, where $\nu$ is the detuning, $\Omega$ is the Rabi frequency, and $\kappa$ is the decay rate.

As shown in Appendix A of the main text, the analytical expressions of $\mathcal B_E$ and $\mathcal B_{SE}$ are
\begin{equation}
    \mathcal B_{SE}(\tau)=\mathcal A(\tau)
    +8\int_0^\tau dt\,\operatorname{Tr}[HZ(t)]-4\mathcal E(\tau)^2,
\end{equation}
\begin{equation}
    \mathcal B_E(\tau)
    =\mathcal A(\tau)+8\int_0^\tau dt\,\operatorname{Tr}[HZ(t)]
    -8\sum_{i,j:p_i+p_j>0}\frac{|Z_{ij}(\tau)|^2}{p_i+p_j},
\end{equation}
respectively, where $\mathcal A(\tau)$ is the dynamical activity,
\begin{equation}
    Z(\tau)=\frac12\int_0^\tau ds\,e^{(\tau-s)\mathcal L}
    [H_{\mathrm{eff}}\rho(s)+\rho(s)H_{\mathrm{eff}}^\dagger],
\end{equation}
and $\mathcal E(\tau)=\int_0^\tau dt\,\operatorname{Tr}[H\rho(t)]$. We write $\rho(\tau)=\sum_i p_i|i\rangle\langle i|$ and $Z_{ij}(\tau)=\langle i|Z(\tau)|j\rangle$.

We calculate the QFI directly from the quantum fidelity.
The quantum fidelity and its square root are defined as
\begin{equation}
    F(\rho,\sigma)=\left(\operatorname{Tr}\sqrt{\sqrt\rho\,\sigma\sqrt\rho}\right)^2,
    \qquad f(\rho,\sigma)=\sqrt{F(\rho,\sigma)}.
    \label{eq_sm_fidelity_definition}
\end{equation}
For pure states $\rho=|\psi\rangle\langle\psi|$ and $\sigma=|\phi\rangle\langle\phi|$, the projector $\rho$ obeys $\sqrt\rho=\rho$. Hence, $\sqrt{\sqrt\rho\,\sigma\sqrt\rho}=|\langle\psi|\phi\rangle|\rho$.
Taking the trace gives $f(\rho,\sigma)=|\langle\psi|\phi\rangle|$ and $F(\rho,\sigma)=|\langle\psi|\phi\rangle|^2$. For a density operator $\rho_\theta$ smoothly parametrized by $\theta$, the fidelity and its square root can be expanded in terms of the QFI $\mathcal I(\theta)$ as
\begin{equation}
    f(\rho_\theta,\rho_{\theta+\delta})
    =1-\frac18\mathcal I(\theta)\delta^2+o(\delta^2),
    \qquad
    F(\rho_\theta,\rho_{\theta+\delta})
    =1-\frac14\mathcal I(\theta)\delta^2+o(\delta^2).
\end{equation}
Thus, we can obtain the QFI from the fidelity as
\begin{equation}
\begin{split}
    \mathcal I(\theta)
    &=\lim_{\delta\to0}\frac{4[1-F(\rho_\theta,\rho_{\theta+\delta})]}{\delta^2}
    =\lim_{\delta\to0}\frac{8[1-f(\rho_\theta,\rho_{\theta+\delta})]}{\delta^2}
\end{split}
    \label{eq_sm_qfi_fidelity}
\end{equation}
The equality of the two limits also follows from $1-F=(1-f)(1+f)$ and $f\to1$ with $\delta\to0$. Below, we use the square root fidelity $f$.

For the perturbation $H_\theta=(1+\theta)H$ and $L_\theta=\sqrt{1+\theta}\,L$, the cMPS $|\Psi_\theta(t)\rangle$ is a pure state of the system and environment. We introduce the operator on the system
\begin{equation}
    \mu_{\theta_1,\theta_2}(t)=\operatorname{Tr}_E
    [|\Psi_{\theta_1}(t)\rangle\langle\Psi_{\theta_2}(t)|].
    \label{eq_sm_cross_operator}
\end{equation}
This is generally a density operator. Its evolution is given by~\cite{gammelmarkFisherInformationQuantum2014a,yangEfficientInformationRetrieval2023}
\begin{equation}
\begin{split}
    \dot\mu_{\theta_1,\theta_2}={}&-i(1+\theta_1)H\mu_{\theta_1,\theta_2}
    +i(1+\theta_2)\mu_{\theta_1,\theta_2}H
    +\sqrt{(1+\theta_1)(1+\theta_2)}L\mu_{\theta_1,\theta_2}L^\dagger\\
    &-\frac12[(1+\theta_1)L^\dagger L\mu_{\theta_1,\theta_2}
    +(1+\theta_2)\mu_{\theta_1,\theta_2}L^\dagger L].
\end{split}
    \label{eq_sm_cross_evolution}
\end{equation}
We express the square root fidelities of the composite and environmental states in terms of $\mu_{\theta_1,\theta_2}$ to calculate $\mathcal I_{SE}(0,\tau)$ and $\mathcal I_E(0,\tau)$, respectively, using \Eref{eq_sm_qfi_fidelity}. We write $\rho_{E,\theta}(\tau)=\operatorname{Tr}_S[|\Psi_\theta(\tau)\rangle\langle\Psi_\theta(\tau)|]$.
Since the composite states are pure, their square root fidelity is
\begin{equation}
\begin{split}
    f(|\Psi_{\theta_1}(\tau)\rangle,|\Psi_{\theta_2}(\tau)\rangle)
    &=|\langle\Psi_{\theta_2}(\tau)|\Psi_{\theta_1}(\tau)\rangle|\\
    &=\left|\operatorname{Tr}_{SE}
    [|\Psi_{\theta_1}(\tau)\rangle\langle\Psi_{\theta_2}(\tau)|]\right|
    =|\operatorname{Tr}_S\mu_{\theta_1,\theta_2}(\tau)|.
\end{split}
    \label{eq_sm_composite_fidelity}
\end{equation}
For the environmental states, we use Uhlmann's theorem~\cite{Nielsen_Chuang_2010}. A unitary on the system $U_S$ changes a purification without changing $\rho_{E,\theta}$. The square root fidelity is the maximum overlap over this freedom,
\begin{equation}
\begin{split}
    f(\rho_{E,\theta_1},\rho_{E,\theta_2})
    &=\max_{U_S}\left|
    \langle\Psi_{\theta_2}(\tau)|(U_S\otimes\mathbb I_E)|\Psi_{\theta_1}(\tau)\rangle
    \right|\\
    &=\max_{U_S}|\operatorname{Tr}_S[U_S\mu_{\theta_1,\theta_2}(\tau)]|.
\end{split}
    \label{eq_sm_uhlmann}
\end{equation}
To evaluate this maximum, we consider the singular value decomposition as $\mu_{\theta_1,\theta_2}(\tau)=V_\mu D_\mu W_\mu^\dagger$, where $D_\mu=\operatorname{diag}(s_1,s_2,\ldots)$ and $s_j\geq0$. Then
\begin{equation}
    |\operatorname{Tr}(U_S\mu_{\theta_1,\theta_2})|
    =\left|\sum_j s_j(W_\mu^\dagger U_SV_\mu)_{jj}\right|
    \leq\sum_j s_j.
\end{equation}
The inequality follows because the absolute value of each diagonal element of a unitary is at most one. Choosing $U_S=W_\mu V_\mu^\dagger$ attains equality. We therefore obtain
\begin{equation}
    f(\rho_{E,\theta_1},\rho_{E,\theta_2})
    =\|\mu_{\theta_1,\theta_2}(\tau)\|_1
    =\sum_j s_j,
    \label{eq_sm_fidelity}
\end{equation}
where $\|\mu\|_1=\operatorname{Tr}\sqrt{\mu^\dagger\mu}$. Both fidelities can thus be evaluated from an system operator. The choice $U_S=\mathbb I_S$ in \Eref{eq_sm_uhlmann} also shows that $f(\rho_{E,\theta_1},\rho_{E,\theta_2})\geq f(|\Psi_{\theta_1}(\tau)\rangle,|\Psi_{\theta_2}(\tau)\rangle)$. We set $\theta_1=0$ and $\theta_2=\epsilon$ to calculate $\mathcal I_{SE}(0,\tau)$ and $\mathcal I_E(0,\tau)$ from \Eref{eq_sm_qfi_fidelity}.
For this comparison between $0$ and $\epsilon$, the leading error is generally linear in $\epsilon$. We use $\epsilon=2\times10^{-3},10^{-3},5\times10^{-4}$.

\begin{figure}[t]
    \centering
    \includegraphics[width=0.70\linewidth]{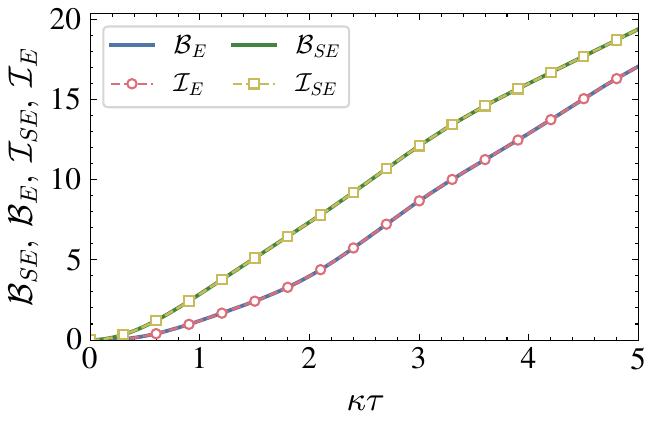}
    \caption{Comparison of the analytical expressions $\mathcal B_E$ (blue solid line) and $\mathcal B_{SE}$ (green solid line) with the QFI obtained independently from quantum fidelities, $\mathcal I_E$ (red dashed line with circles) and $\mathcal I_{SE}$ (yellow dashed line with squares). The initial state is $|g\rangle$. We set $\nu/\kappa=\Omega/\kappa=2$ and consider $0\leq\kappa\tau\leq5$.}
    \label{fig_sm_qfi_comparison}
\end{figure}

Figure~\ref{fig_sm_qfi_comparison} shows the numerical comparison of $\mathcal B_E$ and $\mathcal B_{SE}$ with $\mathcal I_E$ and $\mathcal I_{SE}$ calculated from quantum fidelities, respectively. The results show that the analytical expressions of $\mathcal B_E$ and $\mathcal B_{SE}$ agree with the QFI $\mathcal I_E$ and $\mathcal I_{SE}$, respectively. We also confirm that $\mathcal B_E(\tau)\leq\mathcal B_{SE}(\tau)$ holds for all $\tau$, which is consistent with the theoretical prediction.

\section{Proof of Proposition 1}
\label{sec_sm_proposition}
We consider $H(\omega)=H_0+\omega Q$ with $[Q,H_0]=[Q,L_k]=0$ for every $k$. The operators $H_0$ and $Q$ are Hermitian, and the jump operators are independent of $\omega$. The perturbation is
\begin{equation}
    H_\theta(\omega)=(1+\theta)(H_0+\omega Q),
    \qquad L_{k,\theta}=\sqrt{1+\theta}\,L_k.
\end{equation}

We first show that the output distribution of any fixed continuous measurement and $\mathcal B_E(\tau;\omega)$ are independent of $\omega$.
Since $Q$ is Hermitian, $[Q,L_k]=0$ also gives $[Q,L_k^\dagger]=[Q,L_k^\dagger L_k]=0$. Thus, the unitary $U_\theta(T;\omega)$ describing the evolution of the full cMPS of the system and environment can be factorized as
\begin{equation}
    U_\theta(\tau;\omega)
    =\bigl[e^{-i(1+\theta)\omega\tau Q}\otimes\mathbb I_E\bigr]
    U_\theta(\tau;0),
    \label{eq_sm_dark_unitary}
\end{equation}
where $\mathbb I_E$ is the identity operator on the environment.
Here $U_\theta(\tau;0)$ denotes the evolution at $\omega=0$. 
Applying this factorization to the cMPS and tracing over the system, we obtain
\begin{equation}
\begin{split}
    \rho_{E,\theta}(\tau;\omega)
    &=\operatorname{Tr}_S\bigl[
    (e^{-i(1+\theta)\omega\tau Q}\otimes\mathbb I_E)
    |\Psi_\theta(\tau;0)\rangle\langle\Psi_\theta(\tau;0)|
    (e^{i(1+\theta)\omega\tau Q}\otimes\mathbb I_E)\bigr]\\
    &=\rho_{E,\theta}(\tau;0).
\end{split}
    \label{eq_sm_dark_output}
\end{equation}
Since the environmental state is independent of $\omega$, the quantity $\mathcal B_E$ defined through its QFI satisfies
\begin{equation}
    \mathcal B_E(\tau;\omega)=\mathcal B_E(\tau;0).
    \label{eq_sm_dark_environment_qfi}
\end{equation}
For any fixed continuous measurement, let $M_\Gamma$ be the POVM effect associated with a record $\Gamma$. Then
\begin{equation}
    p_\theta(\Gamma;\omega)
    =\operatorname{Tr}_E[M_\Gamma\rho_{E,\theta}(\tau;\omega)]
    =p_\theta(\Gamma;0).
\end{equation}
Thus, for any fixed continuous measurement, including photon counting and homodyne detection, the probability distribution of any observable constructed from the measurement record is independent of $\omega$. In particular, $\mathcal N$ and $\mathcal S$ are independent of $\omega$. Note that the system state can still depend on $\omega$.

Next, we derive the dependence of $\mathcal B_{SE}(\tau;\omega)$ on $\omega$ and show that it grows without bound as $\omega\to\infty$ when the initial state is not an eigenstate of $Q$.
To evaluate $\mathcal B_{SE}(\tau;\omega)$, we define the generator
\begin{equation}
    K_\omega:=\left.iU_\theta(\tau;\omega)^\dagger
    \partial_\theta U_\theta(\tau;\omega)\right|_{\theta=0}.
\end{equation}
Unitarity implies that this operator is Hermitian $K_\omega^\dagger=K_\omega$. 
From the definition of $K_\omega$, we have
\begin{equation}
    \left.\partial_\theta U_\theta(\tau;\omega)\right|_{\theta=0}
    =-iU_0(\tau;\omega)K_\omega,
\end{equation}
where $U_0$ denotes $U_\theta$ evaluated at $\theta=0$. The initial cMPS $|\Psi_\theta(0)\rangle$ is independent of $\theta$ and $\omega$, so
\begin{equation}
    \left.\partial_\theta|\Psi_\theta(\tau;\omega)\rangle\right|_{\theta=0}
    =-iU_0(\tau;\omega)K_\omega|\Psi_\theta(0)\rangle.
\end{equation}
Writing $\langle O\rangle_0=\langle\Psi_\theta(0)|O|\Psi_\theta(0)\rangle$, the two terms in the QFI of the cMPS become
\begin{equation}
\begin{split}
    \left.\langle\partial_\theta\Psi_\theta(\tau;\omega)|
    \partial_\theta\Psi_\theta(\tau;\omega)\rangle\right|_{\theta=0}
    &=\langle K_\omega U_0(\tau;\omega)^\dagger U_0(\tau;\omega)K_\omega\rangle_0
    =\langle K_\omega^2\rangle_0,\\
    \left.\langle\Psi_\theta(\tau;\omega)|
    \partial_\theta\Psi_\theta(\tau;\omega)\rangle\right|_{\theta=0}
    &=-i\langle K_\omega\rangle_0.
\end{split}
\end{equation}
Since $K_\omega$ is Hermitian, its expectation value is real. Thus,
\begin{equation}
    \mathcal B_{SE}(\tau;\omega)
    =4\bigl(\langle K_\omega^2\rangle_0-\langle K_\omega\rangle_0^2\bigr)
    =:4\operatorname{Var}_0(K_\omega).
    \label{eq_sm_dark_qfi_variance}
\end{equation}

We next calculate $K_\omega$ using the factorization in \Eref{eq_sm_dark_unitary}. Differentiating the two factors gives
\begin{equation}
    \partial_\theta U_\theta(\tau;\omega)
    =-i\omega\tau\bigl[Qe^{-i(1+\theta)\omega\tau Q}\otimes\mathbb I_E\bigr]
    U_\theta(\tau;0)
    +\bigl[e^{-i(1+\theta)\omega\tau Q}\otimes\mathbb I_E\bigr]
    \partial_\theta U_\theta(\tau;0).
\end{equation}
Multiplying by $iU_\theta(\tau;\omega)^\dagger$ from the left and evaluating at $\theta=0$, we obtain
\begin{equation}
\begin{split}
    K_\omega
    &=\omega\tau U_0(\tau;0)^\dagger(Q\otimes\mathbb I_E)U_0(\tau;0)
    +\left.iU_\theta(\tau;0)^\dagger\partial_\theta U_\theta(\tau;0)\right|_{\theta=0}\\
    &=K_0+\omega\tau U_0(\tau;0)^\dagger(Q\otimes\mathbb I_E)U_0(\tau;0).
\end{split}
\end{equation}
Here $K_0$ is the generator for $\omega=0$.
The conditions $[Q,H_0]=[Q,L_k]=[Q,L_k^\dagger]=0$ imply that $Q\otimes\mathbb I_E$ commutes with the composite evolution $U_\theta(\tau;0)$. Therefore,
\begin{equation}
    U_0(\tau;0)^\dagger(Q\otimes\mathbb I_E)U_0(\tau;0)
    =U_0(\tau;0)^\dagger U_0(\tau;0)(Q\otimes\mathbb I_E)
    =Q\otimes\mathbb I_E,
\end{equation}
and hence
\begin{equation}
    K_\omega=K_0+\omega\tau(Q\otimes\mathbb I_E).
    \label{eq_sm_dark_generator}
\end{equation}

We now substitute this result into \Eref{eq_sm_dark_qfi_variance}. With the symmetrized covariance
\begin{equation}
    \operatorname{Cov}_0(A,B)
    :=\frac12\langle AB+BA\rangle_0-\langle A\rangle_0\langle B\rangle_0
\end{equation}
for Hermitian operators $A$ and $B$, expanding the variance gives
\begin{equation}
    \operatorname{Var}_0(K_\omega)
    =\operatorname{Var}_0(K_0)
    +2\omega\tau\operatorname{Cov}_0(K_0,Q\otimes\mathbb I_E)
    +\omega^2\tau^2\operatorname{Var}_0(Q\otimes\mathbb I_E).
\end{equation}
Since $Q$ acts only on the system, its variance in the initial composite state equals that in $|\psi_0\rangle$,
\begin{equation}
    \operatorname{Var}_0(Q\otimes\mathbb I_E)
    =\langle\psi_0|Q^2|\psi_0\rangle-\langle\psi_0|Q|\psi_0\rangle^2
    =:\operatorname{Var}_{\psi_0}(Q).
\end{equation}
Using $\mathcal B_{SE}(\tau;0)=4\operatorname{Var}_0(K_0)$, we obtain
\begin{equation}
    \mathcal B_{SE}(\tau;\omega)
    =\mathcal B_{SE}(\tau;0)
    +8\omega\tau\operatorname{Cov}_0(K_0,Q\otimes\mathbb I_E)
    +4\omega^2\tau^2\operatorname{Var}_{\psi_0}(Q).
    \label{eq_sm_dark_qfi_expansion}
\end{equation}
Since $\mathcal B_E$ is independent of $\omega$, the difference $\Delta=\mathcal B_{SE}-\mathcal B_E$ has the same linear and quadratic contributions.

Finally,
\begin{equation}
    \operatorname{Var}_{\psi_0}(Q)
    =\left\|\bigl(Q-\langle\psi_0|Q|\psi_0\rangle\mathbb I_S\bigr)|\psi_0\rangle\right\|^2
    \label{eq_sm_dark_variance_eigenstate}
\end{equation}
vanishes if and only if $|\psi_0\rangle$ is an eigenstate of $Q$. Otherwise, $\mathcal B_{SE}(\tau;\omega)$ grows without bound as $\omega\to\infty$. Together with the invariance of the measurement probabilities and $\mathcal B_E$, this proves Proposition 1.

\section{Derivation of Eq.~\refMainDarkActivities}
\label{sec_sm_dark_model}
We now consider the three level atom with one dark state in Eq.~\refMainDarkModel\ of the main text. In the notation of Sec.~\ref{sec_sm_proposition},
\begin{equation}
    H_0=\frac{\Omega}{2}(|e\rangle\langle g|+|g\rangle\langle e|),
    \qquad Q=|d\rangle\langle d|,
    \qquad L=\sqrt\gamma\,|g\rangle\langle e|,
\end{equation}
and $|\psi_0\rangle=\sqrt{1-q}|g\rangle+\sqrt q|d\rangle$ with $0<q<1$. The commutation conditions of Proposition 1 hold. Therefore \Eref{eq_sm_dark_environment_qfi} already proves the equality for $\mathcal B_E$. To obtain $\mathcal B_{SE}$, we evaluate the two additional terms in \Eref{eq_sm_dark_qfi_expansion}.

Since $Q^2=Q$ and $\langle\psi_0|Q|\psi_0\rangle=q$, we have $\operatorname{Var}_{\psi_0}(Q)=q(1-q)$, so the third term is $4q(1-q)\omega^2\tau^2$. For the second term, note that $H_0|d\rangle=L|d\rangle=L^\dagger|d\rangle=0$. At $\omega=0$, the dark subspace has no evolution that depends on $\theta$, giving
\begin{equation}
    K_0(Q\otimes\mathbb I_E)=(Q\otimes\mathbb I_E)K_0=0.
\end{equation}
Hence $\operatorname{Cov}_0(K_0,Q\otimes\mathbb I_E)=-q\langle K_0\rangle_0$, and the second term reduces to $-8q\omega\tau\langle K_0\rangle_0$. We evaluate $\langle K_0\rangle_0$. For the evolution at $\omega=0$, the Kraus operators over $dt$ satisfy
\begin{equation}
    \left.\sum_{z=0,1}M_{z,\theta}^\dagger\partial_\theta M_{z,\theta}\right|_{\theta=0}
    =-\left(iH_0+\frac12L^\dagger L\right)dt
    +\frac12L^\dagger L\,dt+O(dt^2)
    =-iH_0dt+O(dt^2).
\end{equation}
Using the orthogonality of the environment records and the completeness of the Kraus operators gives
\begin{equation}
    \frac{d}{dt}\left[
    \left.\langle\Psi_\theta(t;0)|\partial_\theta\Psi_\theta(t;0)\rangle\right|_{\theta=0}\right]
    =-i\operatorname{Tr}[H_0\rho(t;0)].
\end{equation}
So integration yields
\begin{equation}
    \langle K_0\rangle_0
    =i\left.\langle\Psi_\theta(\tau;0)|\partial_\theta\Psi_\theta(\tau;0)\rangle\right|_{\theta=0}
    =\int_0^\tau dt\,\operatorname{Tr}[H_0\rho(t;0)].
\end{equation}
Here $\rho(t;0)$ is the system state at $\theta=\omega=0$. We denote the Lindblad generator at $\omega=0$ by $\mathcal L_0$. Its adjoint satisfies
\begin{equation}
    \mathcal L_0^\dagger H_0
    =i[H_0,H_0]+L^\dagger H_0L-\frac12\{L^\dagger L,H_0\}
    =-\frac\gamma2H_0.
\end{equation}
Consequently,
\begin{equation}
    \frac{d}{dt}\operatorname{Tr}[H_0\rho(t;0)]
    =-\frac\gamma2\operatorname{Tr}[H_0\rho(t;0)].
\end{equation}
For the chosen initial state, $\langle\psi_0|H_0|\psi_0\rangle=0$. Hence $\operatorname{Tr}[H_0\rho(t;0)]=0$ for all $t$, and $\langle K_0\rangle_0=0$. The second term therefore vanishes. Substituting these results into \Eref{eq_sm_dark_qfi_expansion}, together with \Eref{eq_sm_dark_environment_qfi}, gives
\begin{equation}
    \mathcal B_{SE}(\tau;\omega)=\mathcal B_{SE}(\tau;0)+4q(1-q)\omega^2\tau^2,
    \qquad \mathcal B_E(\tau;\omega)=\mathcal B_E(\tau;0).
    \label{eq_sm_dark_model_qfi}
\end{equation}
This is Eq.~\refMainDarkActivities\ of the main text.

\section{General conditions for the sign of $J(\tau)$}
\label{sec_sm_J_general}
To prepare for discussing design principles for efficient and precise quantum clocks based on $J(\tau)$ for specific jump operators, we first derive necessary and sufficient conditions that determine the sign of $J(\tau)$ without assuming a particular form of the jump operators. Using $Z(t)$ and $\mathcal E(t)$ defined in Appendix A of the main text, we introduce
\begin{equation}
    G:=\sum_kL_k^\dagger L_k,
    \qquad W(t):=Z(t)-\mathcal E(t)\rho(t).
    \label{eq_sm_J_centered}
\end{equation}
Since $Z(t)$ and $\rho(t)$ are Hermitian and $\mathcal E(t)$ is real, $W(t)$ is Hermitian. Moreover, $\operatorname{Tr}Z(t)=\mathcal E(t)$ and $\operatorname{Tr}\rho(t)=1$ imply $\operatorname{Tr}W(t)=0$. Differentiating $Z(t)$ gives
\begin{equation}
    \dot Z=\mathcal L Z+\frac12\{H,\rho\}-\frac{i}{4}[G,\rho],
    \qquad Z(0)=0.
    \label{eq_sm_J_Z_evolution}
\end{equation}
Here and below, operators without time arguments are evaluated at $t$. Using $\dot\rho=\mathcal L\rho$ and $\dot{\mathcal E}=\operatorname{Tr}(H\rho)$, we obtain
\begin{equation}
    \dot W=\mathcal L W
    +\frac12\{H-\operatorname{Tr}(H\rho)\mathbb I_S,\rho\}
    -\frac{i}{4}[G,\rho],
    \qquad W(0)=0.
    \label{eq_sm_J_W_evolution}
\end{equation}
Similarly, differentiating $C(t)=8\int_0^t ds\,\operatorname{Tr}[HZ(s)]-4\mathcal E(t)^2$ yields
\begin{equation}
    \dot C=8\operatorname{Tr}[H(Z-\mathcal E\rho)]
    =8\operatorname{Tr}(HW).
    \label{eq_sm_J_C_evolution}
\end{equation}
We define a Hermitian operator $K(t)$ on the system by
\begin{equation}
    \frac12\{\rho(t),K(t)\}=W(t).
    \label{eq_sm_J_K_definition}
\end{equation}
This operator is distinct from the generator $K_\omega$ in Sec.~\ref{sec_sm_proposition}. In the eigenbasis $\rho(t)=\sum_i p_i|i\rangle\langle i|$,
\begin{equation}
    K_{ij}=\frac{2W_{ij}}{p_i+p_j}\quad(p_i+p_j>0),
\end{equation}
where $W_{ij}=\langle i|W|j\rangle$. As for $Z$, $W_{ij}=0$ whenever $p_i=p_j=0$, and the corresponding elements of $K$ can be set to zero. Taking the trace of \Eref{eq_sm_J_K_definition} gives $\operatorname{Tr}(\rho K)=0$. The expression for $\Delta$ in Appendix A can then be written as
\begin{equation}
    \Delta(t)
    =8\sum_{i,j:p_i+p_j>0}\frac{|W_{ij}|^2}{p_i+p_j}
    =4\operatorname{Tr}(\rho K^2)
    =4\operatorname{Tr}(WK).
    \label{eq_sm_J_delta_centered}
\end{equation}
To differentiate $\Delta$, we use
\begin{equation}
    \dot W=\frac12\{\dot\rho,K\}+\frac12\{\rho,\dot K\},
    \qquad
    \operatorname{Tr}(K\dot W)
    =\operatorname{Tr}(\dot\rho K^2)+\operatorname{Tr}(W\dot K).
\end{equation}
Substitution into the derivative of $\Delta=4\operatorname{Tr}(WK)$ eliminates $\dot K$:
\begin{equation}
    \dot\Delta=8\operatorname{Tr}(K\dot W)-4\operatorname{Tr}(\dot\rho K^2).
    \label{eq_sm_J_delta_derivative}
\end{equation}
For a Hermitian $K$, the adjoint Lindblad generator satisfies
\begin{equation}
\begin{split}
    \mathcal L^\dagger(K^2)-(\mathcal L^\dagger K)K-K(\mathcal L^\dagger K)
    &=\sum_k\bigl(L_k^\dagger K^2L_k-L_k^\dagger KL_kK
    -KL_k^\dagger KL_k+KL_k^\dagger L_kK\bigr)\\
    &=\sum_k[L_k,K]^\dagger[L_k,K].
\end{split}
    \label{eq_sm_J_product_identity}
\end{equation}
Using \Eref{eq_sm_J_W_evolution} and $\dot\rho=\mathcal L\rho$, we obtain
\begin{equation}
    \dot\Delta=8\operatorname{Tr}[K\mathcal L(W)]-4\operatorname{Tr}[(\mathcal L\rho)K^2]+8\operatorname{Tr}\!\left[K\left(\frac12\{H-\operatorname{Tr}(H\rho)\mathbb I_S,\rho\}-\frac{i}{4}[G,\rho]\right)\right].
\end{equation}
Using trace duality and $W=\{\rho,K\}/2$, the terms containing $\mathcal L$ become
\begin{equation}
\begin{split}
    8\operatorname{Tr}[K\mathcal L(W)]-4\operatorname{Tr}[(\mathcal L\rho)K^2]
    &=4\operatorname{Tr}\!\left[\rho\bigl(K\mathcal L^\dagger K
    +(\mathcal L^\dagger K)K-\mathcal L^\dagger(K^2)\bigr)\right]\\
    &=-4\sum_k\operatorname{Tr}\!\left[\rho[L_k,K]^\dagger[L_k,K]\right].
\end{split}
\end{equation}
Cyclicity of the trace and $\operatorname{Tr}(\rho K)=0$ give
\begin{equation}
    \operatorname{Tr}\!\left[K\left(\frac12\{H-\operatorname{Tr}(H\rho)\mathbb I_S,\rho\}
    -\frac{i}{4}[G,\rho]\right)\right]
    =\operatorname{Tr}(HW)-\frac{i}{4}\operatorname{Tr}(\rho[K,G]).
\end{equation}
Therefore,
\begin{equation}
    \dot\Delta
    =-4\sum_k\operatorname{Tr}\!\left[\rho[L_k,K]^\dagger[L_k,K]\right]
    +8\operatorname{Tr}(HW)-2i\operatorname{Tr}(\rho[K,G]).
\end{equation}
Subtracting this from \Eref{eq_sm_J_C_evolution}, we obtain
\begin{equation}
    \dot J(t)
    =4\sum_k\left\|[L_k,K(t)]\sqrt{\rho(t)}\right\|_{\mathrm{HS}}^2
    +2i\operatorname{Tr}\!\left[\rho(t)[K(t),G]\right],
    \label{eq_sm_J_evolution}
\end{equation}
where $\|X\|_{\mathrm{HS}}^2:=\operatorname{Tr}(X^\dagger X)$. The first term is nonnegative. The second term is real but can have either sign, so it cannot in general be omitted. Since $J(0)=0$, integration gives
\begin{equation}
    J(\tau)=\int_0^\tau dt\left[
    4\sum_k\left\|[L_k,K(t)]\sqrt{\rho(t)}\right\|_{\mathrm{HS}}^2
    +2i\operatorname{Tr}\!\left[\rho(t)[K(t),G]\right]\right].
    \label{eq_sm_J_sign_integral}
\end{equation}
Thus $J(\tau)$ is positive, zero, or negative according to the sign of this integral.

\section{Proof of Proposition 2}
\label{sec_sm_design_pauli}
Suppose that $[G,H]=0$, $[G,L_k]=\lambda_kL_k$ with real $\lambda_k$, and $[G,\rho(0)]=0$. Since $G$ is Hermitian, $[G,L_k^\dagger]=-\lambda_kL_k^\dagger$. Consequently,
\begin{equation}
\begin{split}
    &[G,-i[H,\rho]]=-i[H,[G,\rho]],\\
    &[G,L_k\rho L_k^\dagger]=\lambda_kL_k\rho L_k^\dagger+L_k[G,\rho]L_k^\dagger-\lambda_kL_k\rho L_k^\dagger=L_k[G,\rho]L_k^\dagger,\\
    &[G,\{G,\rho\}]=\{G,[G,\rho]\}.
\end{split}
\end{equation}
Thus the commutator obeys the closed equation
\begin{equation}
\begin{aligned}
    \frac{d}{dt}[G,\rho(t)]
    &=[G,\dot\rho(t)]=[G,\mathcal L\rho(t)]
    =\mathcal L[G,\rho(t)],\\
    [G,\rho(t)]&=e^{t\mathcal L}[G,\rho(0)]=0.
\end{aligned}
\end{equation}
Cyclicity of the trace gives $\operatorname{Tr}(\rho[K,G])=\operatorname{Tr}([G,\rho]K)=0$. \EEref{eq_sm_J_sign_integral} therefore reduces to
\begin{equation}
    J(\tau)=4\int_0^\tau dt\sum_k
    \left\|[L_k,K(t)]\sqrt{\rho(t)}\right\|_{\mathrm{HS}}^2\geq0.
    \label{eq_sm_design_nonnegative}
\end{equation}
This proves Proposition 2. The same conclusion holds whenever $[G,\rho(t)]=0$ throughout the observation interval, even if the sufficient operator conditions above do not hold.
Under this assumption, $J(\tau)>0$ if and only if at least one $[L_k,K(t)]\sqrt{\rho(t)}$ is nonzero on a set of times of positive measure.

\section{Proof of Proposition 3}
\label{sec_sm_design_ladder}
Consider the ladder model in Eq.~\refMainLaddeerModel, with $H=\sum_n h_n|n\rangle\langle n|$, $L_k=\sum_{n\geq1}\ell_{kn}|n-1\rangle\langle n|$, and $\rho(0)=|n_0\rangle\langle n_0|$. Here $\gamma_n=\sum_k|\ell_{kn}|^2>0$ for $1\leq n\leq n_0$ and $\gamma_0=0$. We have
\begin{equation}
    G=\sum_{n\geq1}\gamma_n|n\rangle\langle n|,
    \qquad
    \sum_kL_k\left(\sum_n x_n|n\rangle\langle n|\right)L_k^\dagger
    =\sum_{n\geq1}\gamma_nx_n|n-1\rangle\langle n-1|,
\end{equation}
where $x_n$ are arbitrary diagonal entries.
The Lindblad generator $\mathcal L$ maps diagonal operators to diagonal operators. Hence $\rho(t)$ remains diagonal and $[G,\rho(t)]=0$. Since $[H,\rho(t)]=[G,\rho(t)]=0$, Eq.~(\ref{eq_sm_J_Z_evolution}) reduces to $\dot Z=\mathcal LZ+H\rho$. Since $Z(0)=0$, $Z(t)$ also remains diagonal. Writing $p_n(t)=\rho_{nn}(t)$ and $z_n(t)=Z_{nn}(t)$, we obtain
\begin{equation}
\begin{split}
    \dot p_n&=\gamma_{n+1}p_{n+1}-\gamma_np_n,
    \qquad p_n(0)=\delta_{n,n_0},\\
    \dot z_n&=\gamma_{n+1}z_{n+1}-\gamma_nz_n+h_np_n,
    \qquad z_n(0)=0.
\end{split}
    \label{eq_sm_design_ladder_populations}
\end{equation}
Components outside the reachable levels $0,\ldots,n_0$ vanish.
Since $\rho(t)$ and $W(t)$ are diagonal, $K(t)$ can be chosen diagonal. We obtain
\begin{equation}
    K(t)=\sum_n k_n(t)|n\rangle\langle n|,
    \qquad k_n(t)=\frac{z_n(t)}{p_n(t)}-\mathcal E(t),
    \qquad\sum_{n=0}^{n_0}p_n(t)k_n(t)=0.
    \label{eq_sm_design_ladder_K}
\end{equation}
The last equality follows from $\operatorname{Tr}W(t)=0$. Since
\begin{equation}
    [L_k,K]\sqrt\rho
    =\sum_{n=1}^{n_0}\ell_{kn}\sqrt{p_n}(k_n-k_{n-1})|n-1\rangle\langle n|,
\end{equation}
\Eref{eq_sm_design_nonnegative} becomes
\begin{equation}
    J(\tau)=4\int_0^\tau dt\sum_{n=1}^{n_0}
    \gamma_np_n(t)[k_n(t)-k_{n-1}(t)]^2\geq0.
    \label{eq_sm_design_ladder_integral}
\end{equation}
No quotient at $t=0$ is needed, since $J(0)=0$.
For every $t>0$, each reachable level has positive probability. Indeed,
\begin{equation}
    p_{n_0}(t)=e^{-\gamma_{n_0}t}>0,
    \qquad
    p_n(t)=\int_0^t ds\,e^{-\gamma_n(t-s)}\gamma_{n+1}p_{n+1}(s)>0
    \quad(n<n_0).
\end{equation}
If $J(\tau)=0$, positivity of the weights in \Eref{eq_sm_design_ladder_integral} and continuity for $t>0$ imply
$k_0(t)=\cdots=k_{n_0}(t)$ throughout $0<t<\tau$. Since all $k_n(t)$ are equal, $\sum_{n=0}^{n_0}p_n(t)k_n(t)=0$ in \Eref{eq_sm_design_ladder_K} and $\sum_{n=0}^{n_0}p_n(t)=1$ imply $k_n(t)=0$ for every reachable level. Thus $W(t)=0$ throughout this interval. For this model, \Eref{eq_sm_J_W_evolution} reads
\begin{equation}
    \dot W=\mathcal LW+[H-\operatorname{Tr}(H\rho)\mathbb I]\rho.
    \label{eq_sm_design_ladder_W_evolution}
\end{equation}
It follows that
\begin{equation}
    [h_n-\operatorname{Tr}(H\rho(t))]p_n(t)=0
    \qquad(0\leq n\leq n_0).
\end{equation}
Since every $p_n(t)$ is positive, $h_0=\cdots=h_{n_0}$ is necessary for $J(\tau)=0$.

Conversely, if the energies of all reachable levels are equal, then $[H-\operatorname{Tr}(H\rho)\mathbb I]\rho=0$. \EEref{eq_sm_design_ladder_W_evolution} becomes $\dot W=\mathcal LW$, and $W(0)=0$ gives $W(t)=0$. Hence $J(\tau)=0$. 
We have therefore shown that $J(\tau)=0$ if and only if $h_0=\cdots=h_{n_0}$. Since $J(\tau)\geq0$, it follows that $J(\tau)>0$ if and only if these energies are not all equal. This proves Proposition 3.

\section{Derivation of \texorpdfstring{$\mathcal S$}{S} for the observable in Fig.~\refMainLadderPanel}
\label{sec_sm_receiver_signal}
We derive $\mathcal S$ for the observable $\Theta(\tau)$ in Fig.~\refMainLadderPanel\ of the main text, which counts photons detected after the emitted field passes through a receiver cavity.
We describe the atom and receiver cavity as a cascaded quantum system~\cite{carmichaelQuantumTrajectoryTheory1993,gardinerDrivingQuantumSystem1993, mirzaSinglephotonTimedependentSpectra2013}.
Let $s=|g\rangle\langle e|\otimes\mathbb I$ and $a=\mathbb I\otimes a_C$, where $a_C$ annihilates a photon in the receiver cavity. Omitting a constant energy shift, we write the Hamiltonian and detected jump operator of the atom and cavity as
\begin{equation}
\begin{split}
    H_{\mathrm{rec}}&=\omega s^\dagger s+\omega_c a^\dagger a
    +\frac{i\sqrt{\gamma\kappa}}2(s^\dagger a-a^\dagger s),\\
    L_{\mathrm{rec}}&=\sqrt\gamma\,s+\sqrt\kappa\,a.
\end{split}
    \label{eq_sm_design_receiver}
\end{equation}
The connection is unidirectional, and the detected amplitude includes both the directly transmitted field and the field emitted by the cavity. The mean count is
\begin{equation}
    \langle\Theta(\tau)\rangle
    =\int_0^\tau dt\,\operatorname{Tr}
    [L_{\mathrm{rec}}^\dagger L_{\mathrm{rec}}\rho_{\mathrm{rec}}(t)],
    \label{eq_sm_receiver_mean}
\end{equation}
where $\rho_{\mathrm{rec}}(t)$ is the density operator of the atom and cavity. Only the atom is perturbed, $\gamma\to(1+\theta)\gamma$ and $\omega\to(1+\theta)\omega$. The receiver parameters $\kappa$, $\omega_c$, and its initial state are fixed. The receiver and detector therefore constitute a fixed measurement on the emitted field. From the definition of $\mathcal S$ in Eq.~\refMainSignal of the main text, the chain rule gives
\begin{equation}
    \mathcal S
    =\left.\partial_\theta\langle\Theta(\tau)\rangle_\theta\right|_{\theta=0}
    =(\gamma\partial_\gamma+\omega\partial_\omega)
    \langle\Theta(\tau)\rangle.
    \label{eq_sm_receiver_signal_atom}
\end{equation}
Here the observation time and the receiver parameters are held fixed when differentiating with respect to $\theta$.

To express this in terms of the time derivative, we temporarily scale all four parameters by a common positive factor $c$:
\begin{equation}
    (\gamma,\omega,\kappa,\omega_c)
    \longrightarrow(c\gamma,c\omega,c\kappa,c\omega_c).
\end{equation}
In \Eref{eq_sm_design_receiver}, the coupling coefficient $\sqrt{\gamma\kappa}$ also acquires the factor $c$. Hence
\begin{equation}
    H_{\mathrm{rec}}\longrightarrow cH_{\mathrm{rec}},
    \qquad L_{\mathrm{rec}}\longrightarrow\sqrt c\,L_{\mathrm{rec}},
    \qquad\mathcal L_{\mathrm{rec}}\longrightarrow c\mathcal L_{\mathrm{rec}},
\end{equation}
where $\mathcal L_{\mathrm{rec}}$ is the Lindblad generator of the atom and cavity. With the initial state fixed, the density operator at time $t$ after this scaling is therefore $\rho_{\mathrm{rec}}(ct)$, evaluated with the original parameters. The detection rate acquires the same factor $c$, so \Eref{eq_sm_receiver_mean} gives
\begin{equation}
\begin{split}
    \langle\Theta(\tau)\rangle_{c\gamma,c\omega,c\kappa,c\omega_c}
    &=\int_0^\tau dt\,c\,\operatorname{Tr}
    [L_{\mathrm{rec}}^\dagger L_{\mathrm{rec}}\rho_{\mathrm{rec}}(ct)]\\
    &=\int_0^{c\tau}du\,\operatorname{Tr}
    [L_{\mathrm{rec}}^\dagger L_{\mathrm{rec}}\rho_{\mathrm{rec}}(u)]\\
    &=\langle\Theta(c\tau)\rangle_{\gamma,\omega,\kappa,\omega_c}.
\end{split}
    \label{eq_sm_receiver_count_scaling}
\end{equation}
The subscripts here specify the parameters used to evaluate the mean count. Thus, multiplying all four parameters by $c$ has the same effect on the mean count as extending the observation time from $\tau$ to $c\tau$. Differentiating both sides of \Eref{eq_sm_receiver_count_scaling} with respect to $c$ at $c=1$ gives
\begin{equation}
    \tau\partial_\tau\langle\Theta(\tau)\rangle
    =(\gamma\partial_\gamma+\omega\partial_\omega
    +\kappa\partial_\kappa+\omega_c\partial_{\omega_c})
    \langle\Theta(\tau)\rangle.
    \label{eq_sm_receiver_time_scaling}
\end{equation}
Combining \Eref{eq_sm_receiver_signal_atom} with \Eref{eq_sm_receiver_time_scaling}, we obtain
\begin{equation}
    \mathcal S
    =(\tau\partial_\tau-\kappa\partial_\kappa-\omega_c\partial_{\omega_c})
    \langle\Theta(\tau)\rangle.
    \label{eq_sm_receiver_signal}
\end{equation}

\section{Proof of Proposition 4}
\label{sec_sm_design_reset}
Let $L=|r\rangle\langle v|$, with $\langle r|r\rangle=1$, and take the initial state to be $|r\rangle$. Define the survival probability and the probability density of the next jump time by
\begin{equation}
    P_0(u)=\|e^{-iH_{\mathrm{eff}}u}|r\rangle\|^2,
    \qquad
    w(u)=\|Le^{-iH_{\mathrm{eff}}u}|r\rangle\|^2=-P_0'(u).
    \label{eq_sm_design_waiting}
\end{equation}
The last equality follows from $H_{\mathrm{eff}}^\dagger-H_{\mathrm{eff}}=iL^\dagger L$. The conditional jump rate $h(u)=w(u)/P_0(u)$, given that no jump has occurred for a duration $u$ since the last reset, is known as the hazard rate. Time independence and the reset imply that successive complete waiting times are independent and identically distributed.

Under the perturbation $H_\theta=(1+\theta)H$, $L_\theta=\sqrt{1+\theta}L$, we have
\begin{equation}
    P_{0,\theta}(u)=P_0((1+\theta)u),\qquad
    w_\theta(u)=(1+\theta)w((1+\theta)u),\qquad
    h_\theta(u)=(1+\theta)h((1+\theta)u).
\end{equation}
For a record $\mathcal R$ of jumps at $0<t_1<\cdots<t_m<\tau$, with $t_0=0$, its probability density is
\begin{equation}
    p_\theta(\mathcal R)=\left[\prod_{j=1}^m w_\theta(t_j-t_{j-1})\right]
    P_{0,\theta}(\tau-t_m).
\end{equation}
The final factor includes the interval with no detection before the observation ends. Let $a_t$ be the time since the most recent jump, or since preparation if no jump has occurred, evaluated just before a possible jump at $t$. Since $P_{0,\theta}(u)=\exp[-\int_0^u h_\theta(v)dv]$, the log probability density is
\begin{equation}
    \log p_\theta(\mathcal R)
    =\int_0^\tau\log h_\theta(a_t)\,dN(t)
    -\int_0^\tau h_\theta(a_t)\,dt.
\end{equation}
At fixed record, differentiation gives
\begin{equation}
    \left.\partial_\theta\log p_\theta(\mathcal R)\right|_{\theta=0}
    =\int_0^\tau\left[1+\frac{a_th'(a_t)}{h(a_t)}\right]
    [dN(t)-h(a_t)dt].
    \label{eq_sm_design_renewal_score}
\end{equation}
Conditioned on the preceding record, the increment $dN(t)-h(a_t)dt$ has zero mean and variance $h(a_t)dt$ to first order. The classical Fisher information of the full jump record and the dynamical activity are
\begin{equation}
\begin{split}
    F_{\mathrm{rec}}(\tau)
    &:=\mathbb E\!\left[\left(\left.\partial_\theta\log p_\theta(\mathcal R)\right|_{\theta=0}\right)^2\right]
    =\mathbb E\int_0^\tau\left[1+\frac{a_th'(a_t)}{h(a_t)}\right]^2h(a_t)dt,\\
    \mathcal A(\tau)&=\mathbb E[N(\tau)]=\mathbb E\int_0^\tau h(a_t)dt.
\end{split}
    \label{eq_sm_design_renewal_fisher}
\end{equation}
Direct detection is a measurement on the environment, so $F_{\mathrm{rec}}(\tau)\leq\mathcal B_E(\tau)$. Thus
\begin{equation}
    J(\tau)\geq F_{\mathrm{rec}}(\tau)-\mathcal A(\tau)
    =\mathbb E\int_0^\tau h(a_t)
    \left\{\left[1+\frac{a_th'(a_t)}{h(a_t)}\right]^2-1\right\}dt.
    \label{eq_sm_design_reset_bound}
\end{equation}
If $h>0$ and $h'\geq0$ on $(0,\tau)$, the integrand is nonnegative. If $h'>0$ on an interval that can be reached with positive survival probability, even the contribution from the first waiting interval is strictly positive. This proves Proposition 4.

\section{Proof of \texorpdfstring{$J(\tau)>0$}{J(tau)>0} for the example in Eq.~\refMainResetModel}
\label{sec_sm_reset_increasing_hazard}
We show that the driven two level atom with $H=\Omega\sigma_x/2$, $L=\sqrt\gamma|g\rangle\langle e|$, and $|\psi_0\rangle=|g\rangle$ has $h'(u)>0$ for all $u>0$ when $0<\Omega\leq\gamma/2$. This establishes the condition used to apply Proposition 4 to the model in the main text. Write the unnormalized state with no detection as $c_g(u)|g\rangle+c_e(u)|e\rangle$. Its amplitudes obey
\begin{equation}
    \dot c_g=-i\frac\Omega2c_e,\qquad
    \dot c_e=-i\frac\Omega2c_g-\frac\gamma2c_e,
    \qquad c_g(0)=1,\quad c_e(0)=0.
\end{equation}
For $0<\Omega<\gamma/2$, solving these equations gives
\begin{equation}
\begin{split}
    c_g(u)&=e^{-\gamma u/4}\left[
    \cosh\!\left(\frac u2\sqrt{\gamma^2/4-\Omega^2}\right)
    +\frac{\gamma}{2\sqrt{\gamma^2/4-\Omega^2}}
    \sinh\!\left(\frac u2\sqrt{\gamma^2/4-\Omega^2}\right)\right],\\
    c_e(u)&=-\frac{i\Omega}{\sqrt{\gamma^2/4-\Omega^2}}
    e^{-\gamma u/4}\sinh\!\left(\frac u2\sqrt{\gamma^2/4-\Omega^2}\right).
\end{split}
\end{equation}
Hence
\begin{equation}
    w(u)=\gamma|c_e(u)|^2
    =\frac{\gamma\Omega^2}{\gamma^2/4-\Omega^2}
    e^{-\gamma u/2}\sinh^2\!\left(\frac u2\sqrt{\gamma^2/4-\Omega^2}\right).
    \label{eq_sm_design_reset_density}
\end{equation}
Both $c_g(u)$ and $c_e(u)$ are linear combinations of exponentials with coefficients $-\gamma/4\pm\sqrt{\gamma^2/4-\Omega^2}/2<0$ multiplying $u$ in the exponent, so both amplitudes approach zero as $u\to\infty$. The probability of observing no jump, $P_0(u)=|c_g(u)|^2+|c_e(u)|^2$, therefore also approaches zero. Since $w(u)=-P_0'(u)$ and $P_0(0)=1$, this gives $\int_0^\infty w(u)du=1$. Moreover,
\begin{equation}
    \frac{d^2}{du^2}\log w(u)
    =-\frac{\gamma^2/4-\Omega^2}
    {2\sinh^2\!\left(\frac u2\sqrt{\gamma^2/4-\Omega^2}\right)}<0.
\end{equation}
At $\Omega=\gamma/2$, the limiting expressions are
\begin{equation}
    w(u)=\frac{\gamma^3}{16}u^2e^{-\gamma u/2},\qquad
    \frac{d^2}{du^2}\log w(u)=-\frac2{u^2}<0.
\end{equation}
To show that $h'(u)>0$, we use $P_0(u)=\int_u^\infty w(s)\,ds$ to write
\begin{equation}
    \frac1{h(u)}=\frac{P_0(u)}{w(u)}
    =\int_0^\infty dv\,\exp[\log w(u+v)-\log w(u)].
\end{equation}
Strict concavity of $\log w$ implies
$\partial_u[\log w(u+v)-\log w(u)]<0$ for $v>0$. The derivative of $1/h(u)$ is therefore negative, and $h'(u)>0$ for all $u>0$. Proposition 4 yields $J(\tau)>0$ for every finite $\tau>0$ when $0<\Omega\leq\gamma/2$.

\section{Proof of Proposition 5}
\label{sec_sm_design_negative}
We first assume $[H,L_k]=0$ for every $k$. Since $H$ is Hermitian, it also commutes with $L_k^\dagger$ and $G=\sum_kL_k^\dagger L_k$. Superscripts $(H)$ and $(0)$ below distinguish the given Hamiltonian from the comparison dynamics with $H=0$, keeping the jump operators and initial state fixed. The evolution between jumps factorizes as
\begin{equation}
    e^{-iH_{\mathrm{eff}}t}=e^{-iHt}e^{-Gt/2}.
\end{equation}
The factors involving $H$ commute with every jump operator. Thus, for any jump record, the corresponding Kraus operator differs from that for $H=0$ only by the final unitary $e^{-iH\tau}$, so
\begin{equation}
    |\Psi_\theta^{(H)}(\tau)\rangle
    =\bigl(e^{-i(1+\theta)H\tau}\otimes\mathbb I_E\bigr)
    |\Psi_\theta^{(0)}(\tau)\rangle.
    \label{eq_sm_design_negative_factorization}
\end{equation}
Tracing out the system gives $\rho_{E,\theta}^{(H)}(\tau)=\rho_{E,\theta}^{(0)}(\tau)$, hence $\mathcal B_E^{(H)}(\tau)=\mathcal B_E^{(0)}(\tau)$. Also,
$\rho^{(H)}(t)=e^{-iHt}\rho^{(0)}(t)e^{iHt}$ and $[H,G]=0$ imply
\begin{equation}
    \mathcal A^{(H)}(\tau)
    =\int_0^\tau dt\,\operatorname{Tr}[G\rho^{(H)}(t)]
    =\mathcal A^{(0)}(\tau).
\end{equation}
Since $C^{(0)}(\tau)=0$, we obtain
\begin{equation}
\begin{split}
    J^{(H)}(\tau)
    &=\mathcal B_E^{(H)}(\tau)-\mathcal A^{(H)}(\tau)\\
    &=\mathcal B_E^{(0)}(\tau)-\mathcal A^{(0)}(\tau)
    =-\Delta^{(0)}(\tau)\leq0.
\end{split}
    \label{eq_sm_design_negative_J}
\end{equation}

To determine when $J(\tau)<0$, we further assume that $H$ and all $L_k$ are diagonal in a common orthonormal basis. Write
\begin{equation}
    H=\sum_i h_i|i\rangle\langle i|,\qquad
    L_k=\sum_i\ell_{ki}|i\rangle\langle i|,\qquad
    |\psi_0\rangle=\sum_i c_i|i\rangle,
\end{equation}
and let $g_i=\sum_k|\ell_{ki}|^2$ be the eigenvalues of $G$. For the comparison dynamics,
\begin{equation}
    \rho_{ij}^{(0)}(t)=c_ic_j^*
    \exp\!\left[t\left(\sum_k\ell_{ki}\ell_{kj}^*
    -\frac{g_i+g_j}{2}\right)\right].
    \label{eq_sm_design_negative_rho}
\end{equation}
We denote the Lindblad generator with $H=0$ by $\mathcal L^{(0)}$. Since all $L_k$ and $G$ are diagonal in this basis, for any system operator $O$ we have
\begin{equation}
    (\mathcal L^{(0)}O)_{ij}
    =\left(\sum_k\ell_{ki}\ell_{kj}^*-\frac{g_i+g_j}{2}\right)O_{ij},
    \qquad [G,O]_{ij}=(g_i-g_j)O_{ij}.
\end{equation}
Both operations multiply each matrix element by a scalar without mixing different matrix elements. Their order therefore does not matter, so
\begin{equation}
    \mathcal L^{(0)}[G,O]=[G,\mathcal L^{(0)}O].
\end{equation}
The same commutation property holds for $e^{t\mathcal L^{(0)}}$. The expression for $Z$ in Appendix A of the main text then gives
\begin{equation}
    Z^{(0)}(\tau)
    =-\frac i4\int_0^\tau ds\,
    e^{(\tau-s)\mathcal L^{(0)}}[G,\rho^{(0)}(s)]
    =-\frac{i\tau}{4}[G,\rho^{(0)}(\tau)].
    \label{eq_sm_design_negative_Z}
\end{equation}
Here $\mathcal E^{(0)}=0$. The expression for $\Delta$ in Appendix A shows that $\Delta^{(0)}=0$ if and only if $Z^{(0)}=0$. For every finite $\tau>0$, the exponential in \Eref{eq_sm_design_negative_rho} is nonzero. Consequently,
\begin{equation}
\begin{split}
    J(\tau)=0
    &\iff [G,\rho^{(0)}(\tau)]=0\\
    &\iff (g_i-g_j)c_ic_j^*=0\quad\text{for all }i,j.
\end{split}
\end{equation}
The last condition means that all basis states with $c_i\ne0$ have the same eigenvalue of $G$, or equivalently that $|\psi_0\rangle$ is an eigenstate of $G$. Together with \Eref{eq_sm_design_negative_J}, this proves the strict inequality stated in Proposition 5.